\documentclass[aps,prb,reprint,superscriptaddress,amsmath,amssymb,floatfix]{revtex4-2}
\usepackage{graphicx}
\usepackage{bm}
\usepackage{xcolor}
\usepackage[colorlinks=true,linkcolor=blue!50!black,citecolor=blue!50!black,urlcolor=blue!50!black]{hyperref}

\newcommand{\Tr}{\operatorname{Tr}}
\newcommand{\Var}{\operatorname{Var}}
\newcommand{\re}{\operatorname{Re}}
\newcommand{\im}{\operatorname{Im}}
\newcommand{\ket}[1]{|#1\rangle}
\newcommand{\bra}[1]{\langle #1|}

\begin{document}

\title{Quantum Fisher Information of Atomic Josephson Junctions from Microwave Admittance} 

\author{Payman Kazemikhah}
\email{payman@princeton.edu}
\affiliation{Laboratory for Topological Quantum Matter and Advanced Spectroscopy, Department of Physics, Princeton University, Princeton, NJ, USA.}
\affiliation{Department of Chemistry, Princeton University, Princeton, NJ, USA.}
\author{Byunghoon Kim}
\affiliation{Laboratory for Topological Quantum Matter and Advanced Spectroscopy, Department of Physics, Princeton University, Princeton, NJ, USA.}
\affiliation{Department of Chemistry, Princeton University, Princeton, NJ, USA.}
\author{Ruolun Zhang}
\affiliation{Laboratory for Topological Quantum Matter and Advanced Spectroscopy, Department of Physics, Princeton University, Princeton, NJ, USA.}
\author{Xiangyu Luo}
\affiliation{Laboratory for Topological Quantum Matter and Advanced Spectroscopy, Department of Physics, Princeton University, Princeton, NJ, USA.}
\author{Yu-Peng Zhu}
\affiliation{Laboratory for Topological Quantum Matter and Advanced Spectroscopy, Department of Physics, Princeton University, Princeton, NJ, USA.}
\author{Md. Shafayat Hossain}
\affiliation{Quantum Materials Intelligence \& Nano Devices (QMIND) Lab, Department of Materials Science and Engineering, University of California Los Angeles (UCLA), CA, USA.}
\author{M. Zahid Hasan}
\email{mzhasan@princeton.edu}
\affiliation{Laboratory for Topological Quantum Matter and Advanced Spectroscopy, Department of Physics, Princeton University, Princeton, NJ, USA.}

\date{\today}

\begin{abstract}
Superconducting scanning-tunneling junctions bring phase-sensitive quantum measurements to the atomic scale, but how much information they contain about the superconducting phase, and how that information can be measured, remains unclear. Here we establish a theory of phase quantum Fisher information (QFI) for flux-biased superconducting junctions. We show that the physical phase variation acts through the tunneling coupling, whose derivative gives the Josephson current. Assigning the phase to the electrode pairing potentials instead introduces extensive charge fluctuations unrelated to the applied flux. With the correct phase description, QFI, inductive response, and zero-point current noise become successive frequency moments of the microwave absorption spectrum. Absorption measured up to a few times the superconducting gap therefore provides a rigorous lower bound on the QFI and captures most of its phase dependence. Exact junction calculations reveal that the simplest two-level Andreev Hamiltonian overestimates the bound-state contribution, because its phase derivative also contains the charge imbalance of the electrodes. The quasiparticle continuum adds a contribution that grows logarithmically with the electronic bandwidth but has a universal phase dependence in the wide-band limit. We further determine how temperature, fermion parity, and circuit fluctuations govern the information accessible to experiment. These results establish a quantitative connection between measurable electrical responses and the quantum geometry of atomic Josephson junctions, opening a route to phase-sensitive investigations of unconventional and topological superconductivity.
\end{abstract}

\maketitle

\section{Introduction}\label{sec:intro}

Scanning tunneling microscopy (STM) resolves superconducting excitations with atomic precision, yet conventional tunneling spectra largely hide a fundamental property: the phase of the superconducting order parameter. Its relative sign across the Fermi surface distinguishes pairing states such as the $d$-wave order of cuprates and the sign-changing gaps of iron-based superconductors~\cite{TsueiKirtley2000,Hanaguri2010}. In topological superconductors, superconducting phase differences also govern Andreev bound states and can couple to fermion parity, with consequences for Majorana excitations in magnetic atom chains and vortex cores~\cite{NadjPerge2014,Wang2018}. STM has become a central probe of these quantum states~\cite{HasanKane2010,YinPanHasan2021}, but ordinary tunneling primarily measures the local density of states and cannot reveal a uniform shift in the superconducting phase. Accessing phase information therefore requires a superconducting reference and a controlled phase difference across the junction.

Recent experimental advances are bringing this capability to the atomic scale. Superconducting STM tips enable Josephson and Andreev spectroscopy of individual atomic contacts~\cite{Naaman2001,Jack2016,Randeria2016,Ast2016,Karan2022,Escribano2025}. Microwave excitation, calibrated reflectometry, and shot-noise measurements now probe the dynamics of superconducting tunneling junctions~\cite{Peters2020,Siebrecht2023,Wit2023,Thupakula2022,Ohnmacht2023}. Related experiments on atomic contacts and semiconductor weak links resolve Andreev-pair excitations, coherent dynamics, fermion-parity changes, and spin-dependent transitions~\cite{Bretheau2013,Janvier2015,Zgirski2011,Olivares2014,vanWoerkom2017,Tosi2019,Hays2021,Park2020}. These developments make it possible to investigate a fundamental question: how much information about the superconducting phase is encoded in an atomic-scale junction, and how much of that information can electrical measurements recover?

Quantum Fisher information (QFI) provides a precise measure of this sensitivity~\cite{Helstrom1976,BraunsteinCaves1994,Paris2009}. For a phase $\phi$ encoded in a quantum state, the QFI $F$ determines the ultimate precision of its estimation by measurements that do not themselves depend on $\phi$. After $\nu$ independent measurements, the variance of an unbiased estimator is bounded below by $1/(\nu F)$. At zero temperature, $F$ is four times the fidelity susceptibility and therefore measures how rapidly the ground state changes with $\phi$~\cite{Zanardi2007,You2007}. This connects phase estimation to the quantum geometry of the state itself. In multiterminal Josephson junctions, the quantum geometric tensor of Andreev states, whose diagonal elements are one quarter of the QFI, has been shown to be accessible through microwave absorption rates~\cite{KleesPRL2020,KleesPRB2021}. QFI also underlies established criteria for multipartite entanglement~\cite{Pezze2009,Hyllus2012,Toth2012} and has been related to dynamical response functions measured by neutron scattering in quantum magnets~\cite{Hauke2016,Scheie2021,Laurell2021}. Extending this connection to superconducting STM would bring quantum-geometric measurements to individual atomic contacts and allow their sensitivity to be resolved into contributions from specific excitations.

A superconducting junction, however, presents a fundamental complication: its QFI depends on how the phase is introduced into the family of quantum states. The phase difference can be represented either in the tunneling amplitude or in the pairing potentials of the electrodes. These descriptions have identical energy spectra and Josephson currents, but their phase-dependent state vectors yield different QFIs. Identifying the phase variation imposed by an external magnetic flux is therefore essential before assigning physical meaning to the quantum-state sensitivity. A second challenge is to connect that sensitivity to experimentally accessible quantities. Microwave admittance, inductance, and current noise probe different aspects of the junction response, while Andreev bound states and continuum quasiparticles contribute over different frequency ranges. Temperature, fermion parity, charge detection, and fluctuations of the phase-biasing circuit further determine which parts of the quantum information can be recovered.

Here we develop a theory that addresses these questions and links the quantum geometry of superconducting atomic junctions to measurable electrical responses. For a flux-biased point contact, we show that the physical phase variation acts through the tunnel coupling, whose derivative is the Josephson current operator. The corresponding QFI, inductive response, and zero-point current fluctuations are successive frequency moments of the microwave absorption spectrum, yielding exact sum rules. Absorption measured up to a finite frequency gives a rigorous lower bound on the QFI and captures most of its phase dependence. An exact solution for a single-channel contact reveals two features. First, the simplest two-level Andreev Hamiltonian~\cite{IvanovFeigelman1999} overestimates the bound-state QFI because its phase derivative contains an additional electrode charge-imbalance contribution. Second, continuum quasiparticles contribute a large part of the QFI. Their contribution contains a phase-independent term that grows logarithmically with the bandwidth, while its phase-dependent part becomes universal in the wide-band limit. We extend the framework to finite-length and interacting junctions and determine how temperature, parity, charge counting, and circuit fluctuations affect the information accessible to measurement. These results provide a quantitative foundation for probing superconducting phase sensitivity and quantum geometry at the atomic scale. 

Our approach builds on, and differs from, these studies of quantum geometry in Josephson junctions~\cite{KleesPRL2020,KleesPRB2021}. They attach the phases to the pairing potentials of the leads and describe the Andreev states by an effective Hamiltonian obtained in the limit of a large superconducting gap, with the aim of characterizing topology in the space of phases. Our work differs in four ways. First, we keep the electrodes explicitly and find that the QFI then depends on where the phase is attached. We identify the description that corresponds to a flux bias. The pairing-gauge description overestimates the Andreev-pair contribution. The overestimate vanishes in the large-gap limit. It becomes large when the Andreev levels lie close to the gap edge, as they do in point contacts at small phase difference or low transmission. Second, our sum rules include the quasiparticle continuum, which dominates tunnel junctions, and they do not require resolved absorption lines. Third, we determine how temperature, fermion parity, charge counting, and fluctuations of the biasing loop limit the information an experiment can recover. Fourth, we treat geometries specific to STM, including three-dimensional apices and the electrostatics of junctions with a normal region.

Several ingredients of the theory are known from other contexts. The quantization of superconducting circuits has shown that a time-dependent flux singles out one phase description. It is fixed by the capacitances of the junctions~\cite{You2019} and, in extended devices, by the geometry and the field profile~\cite{Riwar2022}. Related corrections appear in low-energy models of driven topological junctions~\cite{Kenawy2022}. For Andreev level qubits, the charge neutrality of the electrodes was found to add a phase factor to the two-level Hamiltonian~\cite{Zazunov2003,Zazunov2005}. The microwave admittance of a short contact, including its continuum, was calculated in the wide-band limit~\cite{Kos2013}. Here we connect these results to the quantum geometry of the junction. Detailed derivations and numerical validations are given in the Supplemental Material (SM) at the end of this article.

\begin{figure*}[t]
\includegraphics[width=\textwidth]{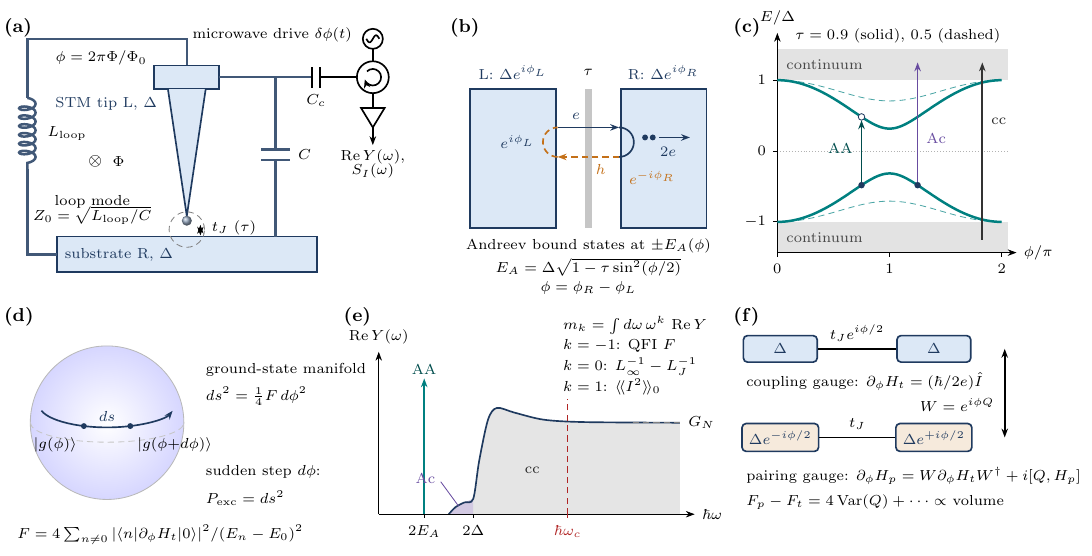}
\caption{\textbf{Phase-biased STM junction and the origin of the phase information.} (a) Setup. The tip (L) and the substrate (R) are closed into a superconducting loop of inductance $L_{\rm loop}$. The flux $\Phi$ fixes the phase difference $\phi=2\pi\Phi/\Phi_0$. With the capacitance $C$, the loop forms a mode of impedance $Z_0=\sqrt{L_{\rm loop}/C}$. Its fluctuations limit how sharply $\phi$ is defined (Sec.~\ref{sec:loop}). A weak microwave drive $\delta\phi(t)$ enters through a coupling capacitor $C_c$. A circulator and an amplifier separate the reflected signal, which gives the admittance $\re Y(\omega)$ and the current noise $S_I(\omega)$. The dashed circle marks the contact shown in (b). (b) Andreev reflection at the contact. An electron ($e$) is reflected as a hole ($h$) at electrode R. It acquires the phase $e^{-i\phi_R}$ and transfers a Cooper pair. The reverse process at L closes the path and forms Andreev bound states at $\pm E_A(\phi)$. (c) Andreev levels for $\tau=0.9$ (solid) and $0.5$ (dashed), with the quasiparticle continuum in gray. In the ground state the level at $-E_A$ is occupied (filled circles). Arrows mark Andreev-pair (AA), Andreev--continuum (Ac), and continuum--continuum (cc) excitations. (d) The QFI is the metric of the ground-state manifold. States at $\phi$ and $\phi+d\phi$ are separated by $ds^2=F\,d\phi^2/4$. This is also the probability $P_{\rm exc}$ that a sudden phase step $d\phi$ excites the junction. (e) Schematic absorption spectrum. It contains the Andreev-pair line at $2E_A$, the Andreev--continuum part above $E_A+\Delta$, and the continuum part above $2\Delta$, which approaches the normal-state conductance $G_N$. The frequency moments $m_k$ give the QFI ($k=-1$), the inductive weight ($k=0$), and the zero-point current noise ($k=1$), Eq.~(\ref{eq:sumrules}). Data up to $\omega_c$ give the lower bound $F_<$ of Eq.~(\ref{eq:window}). (f) The coupling and pairing gauges are related by $W=e^{i\phi Q}$ with $Q=(N_R-N_L)/4$. Only the coupling gauge has the current as its phase derivative. The pairing gauge adds the variance of the charge imbalance, which grows with the electrode volume.}
\label{fig:schematic}
\end{figure*}

\section{Model and phase quantum Fisher information}\label{sec:model}
We consider two superconducting electrodes, L (tip) and R (substrate) [Fig.~\ref{fig:schematic}(a)]. They are described by Bardeen--Cooper--Schrieffer (BCS) Hamiltonians $H_L$ and $H_R$ with real gaps and are coupled across a contact region. The loop flux $\Phi$ sets the gauge-invariant phase difference $\phi=2\pi\Phi/\Phi_0$. We attach the phase to the tunnel coupling,
\begin{equation}
H_t(\phi)=H_L+H_R-\sum_{\sigma}\sum_{i\in L,j\in R}\big(t_{ij}e^{i\phi/2}c^\dagger_{i\sigma}c_{j\sigma}+{\rm H.c.}\big).
\label{eq:Ht}
\end{equation}
The phase derivative of this Hamiltonian is the current operator,
\begin{equation}
O\equiv\partial_\phi H_t=\frac{\hbar}{2e}\hat I,\qquad \hat I=\frac{ie}{\hbar}[H_t,N_R],
\label{eq:current}
\end{equation}
where $N_{L,R}$ are the electron numbers of the electrodes. We call Eq.~(\ref{eq:Ht}) the coupling gauge and $O$ the phase vertex.

The QFI of a family of states $\rho(\phi)$ is $F=\Tr(\rho L^2)$. Here the symmetric logarithmic derivative $L$ is defined by $\partial_\phi\rho=(L\rho+\rho L)/2$~\cite{BraunsteinCaves1994,Paris2009}. Geometrically, $F/4$ is the metric of the manifold of states. States at $\phi$ and $\phi+d\phi$ are separated by the distance $ds^2=F\,d\phi^2/4$ [Fig.~\ref{fig:schematic}(d)]. The faster the state changes with $\phi$, the easier it is to distinguish neighboring phases. For a nondegenerate ground state $\ket{0}$ with excited states $\ket{n}$,
\begin{equation}
F^{(0)}=4\sum_{n\neq0}\frac{|\bra{n}O\ket{0}|^2}{(E_n-E_0)^2}.
\label{eq:qfi_pure}
\end{equation}
Each excitation thus contributes in proportion to the squared matrix element of the current and inversely to the square of its energy. In mean-field theory the ground state is a BCS state. We use the Nambu basis $\psi_i=(c_{i\uparrow},c^\dagger_{i\downarrow})^T$, the Bogoliubov--de Gennes (BdG) Hamiltonian $h(\phi)$, its single-particle eigenstates $\ket{a}$ with energies $\varepsilon_a$, and the single-particle vertex $o=\partial_\phi h$. Then Eq.~(\ref{eq:qfi_pure}) becomes
\begin{equation}
F^{(0)}=4\sum_{\varepsilon_a<0<\varepsilon_b}\frac{|\bra{b}o\ket{a}|^2}{(\varepsilon_b-\varepsilon_a)^2}=2\Tr\big[(\partial_\phi P)^2\big],
\label{eq:qfi_bdg}
\end{equation}
where $P$ projects onto the negative-energy states (SM, Sec.~S2).

The QFI has a direct dynamical meaning. If the flux changes suddenly by $d\phi$, the electrons have no time to follow. The probability of finding the junction outside its new ground state is then $F\,d\phi^2/4$. As a bound on precision, $F$ applies to measurements whose operators do not depend on $\phi$, such as measurements of charge, or of the excitations after a sudden step to a fixed reference phase. The current operator in Eq.~(\ref{eq:current}) itself depends on $\phi$. A direct measurement of the current is therefore not limited by $F$, and for weakly coupled electrodes its Fisher information can exceed $F$ (SM, Sec.~S2). Spectroscopic measurements, which obtain $\phi$ from the excitation energies, are not limited by $F$ either.

We make the following assumptions. The electrodes are described by mean-field BCS theory with fixed gaps, and the ground state is nondegenerate. The phase $\phi$ is a classical parameter set by the flux. Each electrode is an equipotential, so the voltage induced by a changing flux drops across the contact region. The charging energy of the contact is neglected. We relax several of these assumptions later. Sections~\ref{sec:thermal} and \ref{sec:loop} treat temperature and fluctuations of the loop. The SM treats self-consistent gaps, normal regions, and an interacting quantum dot.

\section{Dependence on the phase gauge}\label{sec:gauge}
The phase can also be attached to the order parameters. Let $Q=(N_R-N_L)/4$ and $W(\phi)=e^{i\phi Q}$. The Hamiltonian $H_p=WH_tW^\dagger$ has real tunneling amplitudes and gaps $\Delta e^{\mp i\phi/2}$ on L and R [Fig.~\ref{fig:schematic}(f)]. We call it the pairing gauge. The two Hamiltonians have the same spectrum, with eigenstates $\ket{n_p}=W\ket{n_t}$. They are routinely interchanged in calculations of Andreev spectra and Josephson currents. Their phase derivatives, however, differ,
\begin{equation}
\partial_\phi H_p=W(\partial_\phi H_t)W^\dagger+i[Q,H_p].
\label{eq:vertex_gauge}
\end{equation}
Between eigenstates this gives
\begin{equation}
\bra{m_p}\partial_\phi H_p\ket{n_p}=O_{mn}-i(E_m-E_n)Q_{mn},
\label{eq:vertex_me}
\end{equation}
where $O_{mn}$ and $Q_{mn}$ are matrix elements between eigenstates of $H_t$. Inserting Eq.~(\ref{eq:vertex_me}) into Eq.~(\ref{eq:qfi_pure}) gives
\begin{equation}
F_p=F_t+4\Var(Q)+8\sum_{n\neq0}\frac{\im(O_{n0}^*Q_{n0})}{E_n-E_0}.
\label{eq:Fp}
\end{equation}
The ground-state QFI therefore depends on the gauge.

Which choice describes the experiment? Consider a flux that varies in time. After the transformation $W$, the Schr\"odinger equation with $H_t(\phi(t))$ has the Hamiltonian
\begin{equation}
K_p=H_p-\hbar\dot\phi\,Q=H_p-\frac{eV}{2}(N_R-N_L),
\label{eq:Kp}
\end{equation}
where $V=\hbar\dot\phi/2e$ is the Josephson voltage. The extra term is the electrostatic energy of the charge imbalance in this voltage. For a drive $\delta\phi(t)=a\cos\omega t$ it adds $\hbar a\omega\sin(\omega t)\,Q$ to the perturbation. At resonance this term cancels the commutator in Eq.~(\ref{eq:vertex_me}). Transition amplitudes, and hence absorption spectra, are therefore set by $O_{mn}$ in both descriptions (SM, Sec.~S4). The static family $H_p(\phi)$ is different. It describes a rotation of the order-parameter phases of the electrodes at fixed flux, which the loop does not perform. The same distinction is central to the quantization of superconducting circuits with a time-dependent flux~\cite{You2019,Riwar2022}.

The difference is clearest for decoupled electrodes. At $t_{ij}=0$ the coupling-gauge Hamiltonian does not depend on $\phi$, so $F_t=0$. In contrast, $H_p(\phi)=e^{i\phi Q}(H_L+H_R)e^{-i\phi Q}$ and
\begin{equation}
F_p=4\Var(Q)=\frac14\sum_{j,k}\frac{\Delta_j^2}{E_{jk}^2}\simeq\frac{\pi}{4}\big(\nu_LV_L\Delta_L+\nu_RV_R\Delta_R\big),
\label{eq:artefact}
\end{equation}
where $E_{jk}$ are the quasiparticle energies, $\nu_j$ is the normal density of states per spin and volume, and $V_j$ is the volume of electrode $j$. For two half-filled chains of $N_L$ sites, $4\Var(Q)\simeq N_L\Delta/4t=N_La/2\xi$ with $\xi=\hbar v_F/\Delta$. The pairing-gauge QFI thus contains the particle-number fluctuations of the BCS states in the electrodes. These fluctuations make the absolute phase of each order parameter well defined, but the flux does not change that phase. Consider all parametrizations $e^{i\phi\Lambda}H_te^{-i\phi\Lambda}$ with $\Lambda=\lambda_LN_L+\lambda_RN_R$. The coupling gauge ($\Lambda=0$) is the only one whose QFI vanishes for decoupled electrodes. It is also the only one whose phase derivative is the current operator (\ref{eq:current}) (SM, Sec.~S4). In the rest of the paper, $F\equiv F_t$ denotes the QFI in the coupling gauge.

This uniqueness assumes that the phase enters through a single set of tunnel bonds, as in a point contact. A contact with a normal region between two barriers is different. There the phase drop can be divided between the barriers, with a share $\alpha$ on the left barrier and $1-\alpha$ on the right one. Changing $\alpha$ is a phase-dependent gauge transformation generated by the charge $N_N$ of the normal region. The argument that led to Eq.~(\ref{eq:Fp}) then gives
\begin{equation}
F(\alpha)=F_{\min}+\Var(N_N)\,(\alpha-\alpha^*)^2
\label{eq:alpha}
\end{equation}
exactly (SM, Sec.~S10). A driven measurement couples to the current weighted by the shares $\alpha$ and $1-\alpha$. These shares are set by the capacitive division of the probe voltage, as for two junctions in a superconducting circuit~\cite{You2019}, and the absorption measures $F(\alpha)$ through the sum rules of Sec.~\ref{sec:sumrules}. $F_{\min}$ is the QFI for $\phi$ when the phase of the normal region is unknown. Finite-element electrostatics of STM tip--island--substrate geometries gives $\alpha_C=0.42$--$0.91$. Three-dimensional models of adatom chains give $0.52$--$0.77$, inside this range. For a normal region of 20 sites, a driven measurement therefore sees values of $F(\alpha_C)$ between $F_{\min}$ and $1.69\,F_{\min}$ (SM, Sec.~S10). Interactions do not remove this effect. A quantum dot with interaction energy $U$ and tunneling rate $\Gamma$ is a normal region of one site. Its charge fluctuations fall by a factor of 9--13 between $U=10\Gamma$ and $U=80\Gamma$, and the absolute change of $F$ with $\alpha$ falls with them. The relative change even grows slowly, because $F_{\min}$ falls faster. At $U=80\Gamma$, $F$ still changes by up to a factor of 3.6 with $\alpha$ (SM, Sec.~S12).

A point contact between electrodes with fixed gaps has no normal region, and its QFI is unique. There the phase difference imposed by the flux drops entirely across the single set of contact bonds, so electrostatics cannot redistribute it. This is a good description of weakly coupled contacts. In highly transparent contacts a self-consistent gap takes up part of the phase difference inside the electrodes (SM, Sec.~S11). Electrostatics still enters the problem in three indirect ways. First, the electrostatic potential near the apex shapes the tunnel barrier and so sets the transmissions $\tau_i$, which are inputs of the theory. Second, the capacitance $C$ between tip and substrate forms, together with the loop inductance, the loop mode whose zero-point fluctuations limit how sharply $\phi$ is defined. The charging energy $e^2/2C$ enters through this mode (Sec.~\ref{sec:loop}). Third, the capacitance adds a purely reactive term $i\omega C$ to the admittance. This term does not contribute to $\re Y$ and therefore not to the sum rules of Sec.~\ref{sec:sumrules}. It must, however, be subtracted from $\im Y$ before the inductance $L_J$ is extracted (SM, Sec.~S3).

\begin{figure*}[t]
\includegraphics[width=\textwidth]{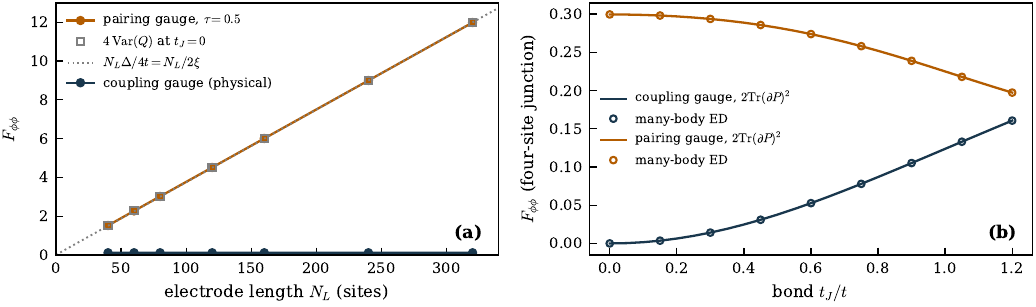}
\caption{\textbf{Gauge dependence of the phase QFI.} (a) Chain model ($\tau=0.5$, $\phi=\pi/2$, $\Delta/t=0.15$). The coupling-gauge QFI does not depend on the electrode length. The pairing-gauge QFI grows linearly and follows $4\Var(Q)$ of the decoupled electrodes (squares) and its asymptote $N_L\Delta/4t$ (dotted line). (b) Four-site junction ($\mu=0.3t$, $\Delta=0.6t$, $\phi=1.1$). Many-body exact diagonalization (ED, circles) agrees with $2\Tr(\partial_\phi P)^2$ (lines) in both gauges. Only the coupling-gauge QFI vanishes for decoupled electrodes.}
\label{fig:gauge}
\end{figure*}

Figure~\ref{fig:gauge}(a) illustrates Eq.~(\ref{eq:Fp}) for the chain model of Sec.~\ref{sec:contact} at $\tau=0.5$, $\phi=\pi/2$, and $\Delta/t=0.15$. The coupling-gauge QFI equals $0.1092$ for all electrode lengths $N_L\geq80$. It changes by $10^{-4}$ between $N_L=40$ and $80$. The pairing-gauge QFI grows from $1.52$ at $N_L=40$ to $11.99$ at $N_L=320$ and follows $4\Var(Q)$ of the decoupled electrodes. Figure~\ref{fig:gauge}(b) compares Eq.~(\ref{eq:qfi_bdg}) with many-body exact diagonalization (ED) of a four-site junction in both gauges. As the bond $t_J$ goes to zero, the coupling-gauge QFI vanishes ($0.0869$, $0.0064$, and $0$ for $t_J/t=0.8$, $0.2$, and $0$). The pairing-gauge QFI tends to $0.2996$.

\section{Admittance sum rules and bounds}\label{sec:sumrules}
A weak phase modulation $\delta\phi(t)=a\cos\omega t$ corresponds to a voltage $V=(\hbar/2e)\delta\dot\phi$ across the junction. The junction absorbs the power $P=\frac12|V_\omega|^2\re Y(\omega)$ [Fig.~\ref{fig:schematic}(e)]. At zero temperature the golden rule gives
\begin{gather}
\re Y(\omega)=\Big(\frac{2e}{\hbar}\Big)^2\frac{\chi''(\hbar\omega)}{\omega},\label{eq:ReY}\\
\chi''(E)=\pi\textstyle\sum_n|O_{n0}|^2\delta(E-E_n+E_0).\nonumber
\end{gather}
The same current matrix elements and excitation energies enter Eq.~(\ref{eq:qfi_pure}). Each transition that contributes to the QFI therefore also absorbs microwaves, at the frequency $(E_n-E_0)/\hbar$ and with a strength set by the same matrix element. We define the moments $m_k=\int_0^\infty d\omega\,\omega^k\re Y(\omega)$ of the regular, finite-frequency part of the admittance. Then
\begin{equation}
F^{(0)}=\frac{\hbar}{\pi e^2}m_{-1},\quad
\chi_s=\frac{\hbar^2}{2\pi e^2}m_0,\quad
\langle\!\langle\hat I^2\rangle\!\rangle_0=\frac{\hbar}{\pi}m_1.
\label{eq:sumrules}
\end{equation}
Here $\chi_s\equiv\langle\partial_\phi^2H_t\rangle-\partial_\phi^2E_0=(\hbar/2e)^2(L_\infty^{-1}-L_J^{-1})$ is the difference between two inverse inductances. The high-frequency one is $L_\infty^{-1}=(2e/\hbar)^2\langle\partial^2_\phi H_t\rangle$. It is the response of the junction before its state can adjust, at frequencies above the electron bandwidth. The static Josephson one is $L_J^{-1}=(2e/\hbar)^2\partial_\phi^2E_0$, the response after the state has adjusted. The quantity $\langle\!\langle\hat I^2\rangle\!\rangle_0$ is the zero-point current noise. The second relation follows from second-order perturbation theory, $\partial^2_\phi E_0=\langle\partial^2_\phi H_t\rangle-2\sum_n|O_{n0}|^2/(E_n-E_0)$. It is the inductive sum rule of the junction, the analog of the Ferrell--Glover--Tinkham sum rule of bulk superconductors~\cite{FerrellGlover1958,TinkhamFerrell1959} (SM, Sec.~S3). The first relation is an example of the general link between the fidelity susceptibility and the dissipative response~\cite{You2007,Hauke2016}. Equations~(\ref{eq:sumrules}) are the phase analogs of the Souza--Wilkens--Martin sum rules, which relate the quantum metric of insulators to their optical absorption~\cite{Souza2000,Resta1999}. For Andreev states in multiterminal junctions, the analogous connection between the quantum geometric tensor and microwave absorption rates was established in the large-gap limit~\cite{KleesPRL2020,KleesPRB2021}. Equations~(\ref{eq:sumrules}) extend it to the full spectrum, including the quasiparticle continuum, and add the inductive and noise moments.

All spectral weight lies above the lowest excitation energy $\Delta_1$. Low-frequency weight increases $m_{-1}$ more than $m_0$ or $m_1$. The Cauchy--Schwarz inequality $m_{-1}m_1\geq m_0^2$ and this ordering of the moments give
\begin{equation}
\frac{\chi_s^2}{\Var(O)}\leq F^{(0)}\leq\frac{2\chi_s}{\Delta_1}\leq\frac{4\Var(O)}{\Delta_1^2}.
\label{eq:bounds}
\end{equation}
Conversely, the response functions bound the excitation gap,
\begin{equation}
\Delta_1\leq 2\chi_s/F^{(0)}.
\label{eq:gapbound}
\end{equation}
This parallels the bound of Onishi and Fu, which relates the optical gap to quantum geometry and optical weight~\cite{OnishiFu2024}. Often $\re Y$ is measured only up to a frequency $\omega_c$. The weight above $\omega_c$ then bounds the unmeasured part of the QFI,
\begin{gather}
F_<\leq F^{(0)}\leq F_<+\delta F_>,\label{eq:window}\\
\delta F_>=\min\Big\{\frac{2(\chi_s-\chi_s^<)}{E_c},\frac{4[\Var(O)-\Var^<(O)]}{E_c^2}\Big\},\nonumber
\end{gather}
where $E_c=\hbar\omega_c$ and $F_<$, $\chi_s^<$, and $\Var^<$ are the contributions of transitions below $E_c$. The bound follows because a transition above $E_c$ contributes to the QFI at most $2/E_c$ times its contribution to the inductive weight. The gap bound also holds for band-limited data, $\Delta_1\leq2\chi_s^</F_<$ (SM, Sec.~S3).

Table~\ref{tab:bounds} evaluates these bounds for the chain model. For $\tau=0.9$ and $\phi=0.8\pi$ the QFI is $F^{(0)}=0.661$. Equation~(\ref{eq:window}) then gives the intervals $[0.454,1.274]$, $[0.493,0.975]$, and $[0.550,0.750]$ for $\hbar\omega_c=2.5\Delta$, $4\Delta$, and $8\Delta$.

These intervals are narrow only because $\Delta/t$ is large in this example. The admittance $\re Y$ approaches its normal-state value up to the electrode bandwidth (Sec.~\ref{sec:uv}). The inductive and noise moments therefore contain spectral weight far above the microwave range, and they grow with the bandwidth. For the same contact, the ratio of the upper bound $2\chi_s/\Delta_1$ to the lower bound $\chi_s^2/\Var(O)$ rises from 12 at $\Delta/t=0.15$ to about 400 at $\Delta/t=0.005$. In metallic electrodes $\Delta/t$ is smaller still, and $\chi_s$ and $\Var(O)$ cannot be measured with microwaves. The upper limits in Eqs.~(\ref{eq:bounds}) and (\ref{eq:window}) then serve as checks of models, not as experimental bounds.

Two results remain useful for experiments. First, $F_<$ follows directly from the data below $\omega_c$ and is a rigorous lower bound. The band-limited gap bound uses the same data. At $\Delta/t=0.005$ and $\hbar\omega_c=4\Delta$ it gives $\Delta_1\leq1.15\Delta$, close to the actual value $0.87\Delta$. Second, the high-frequency tail of $\re Y$ hardly depends on $\phi$ (Sec.~\ref{sec:uv}). Changes of $F$ with $\phi$ then come from frequencies of a few $\Delta/\hbar$ and can be extracted from band-limited data. Transitions below $4\Delta$ carry $97\%$ of $F(\phi)-F(0)$ for this contact and about two thirds of it in the tunnel limit.

\begin{table*}[t]
\caption{\textbf{Sum-rule bounds on the QFI.} Chain model at $\Delta/t=0.15$ (exact solution with semi-infinite leads). The columns give the lower bound $\chi_s^2/\Var(O)$, the QFI, the upper bound $2\chi_s/\Delta_1$, the lowest excitation energy $\Delta_1=2E_A$, the gap bound $2\chi_s/F^{(0)}$ (both in units of $\Delta$), and the band-limited bounds of Eq.~(\ref{eq:window}) for $\hbar\omega_c=4\Delta$.}
\label{tab:bounds}
\begin{ruledtabular}
\begin{tabular}{cccccccc}
$\tau$ & $\phi/\pi$ & $\chi_s^2/\Var(O)$ & $F^{(0)}$ & $2\chi_s/\Delta_1$ & $\Delta_1/\Delta$ & $2\chi_s/(F^{(0)}\Delta)$ & Eq.~(\ref{eq:window}), $4\Delta$\\
\hline
0.5 & 0.55 & 0.077 & 0.118 & 0.465 & 1.705 & 6.737 & [0.047, 0.217]\\
0.5 & 0.90 & 0.104 & 0.205 & 0.638 & 1.478 & 4.603 & [0.132, 0.305]\\
0.9 & 0.55 & 0.166 & 0.254 & 1.526 & 1.411 & 8.475 & [0.083, 0.574]\\
0.9 & 0.90 & 0.292 & 1.156 & 3.549 & 0.807 & 2.478 & [0.990, 1.466]\\
0.99 & 0.55 & 0.216 & 0.304 & 2.429 & 1.320 & 10.557 & [0.066, 0.825]\\
0.99 & 0.90 & 0.382 & 2.622 & 9.187 & 0.461 & 1.616 & [2.396, 3.123]%

\end{tabular}
\end{ruledtabular}
\end{table*}

\section{Single-channel contact}\label{sec:contact}
\subsection{Chain model and exact solution}
\begin{figure*}[t]
\includegraphics[width=\textwidth]{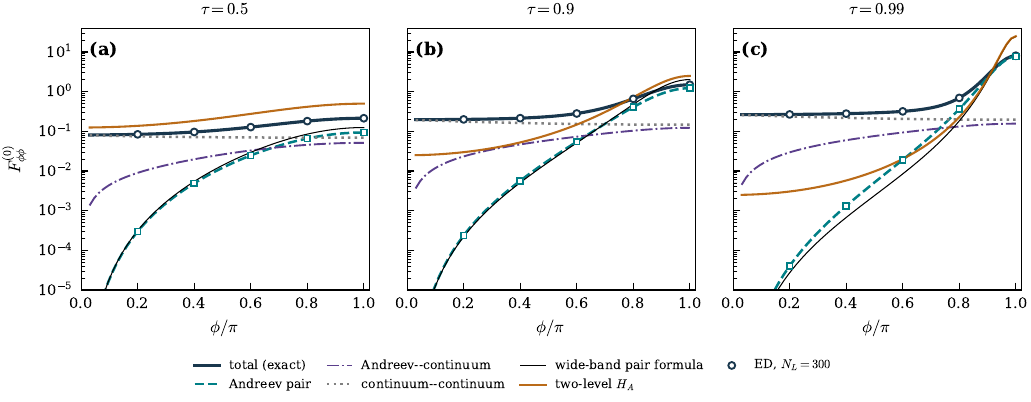}
\caption{\textbf{Ground-state phase QFI of a single-channel contact and its parts.} Chain model at $\Delta/t=0.15$, exact solution with semi-infinite leads, for $\tau=0.5$, $0.9$, and $0.99$. Lines show the total (thick), the Andreev pair $F_{\rm AA}$ (dashed), the Andreev--continuum part $F_{\rm Ac}$ (dash-dotted), and the continuum--continuum part $F_{\rm cc}$ (dotted). Symbols show exact diagonalization of finite chains with $N_L=300$ (circles for the total, squares for the pair). The thin black line is the wide-band pair result (\ref{eq:Fpair}) at the nominal $\tau$. The orange line is the result of the two-level Andreev Hamiltonian $H_A$.}
\label{fig:micro}
\end{figure*}

We now compute the phase QFI of a single-channel contact exactly. The goal is to separate the contributions of the Andreev pair and of the quasiparticle continuum, and to follow them as functions of the transmission $\tau$, the phase $\phi$, and the ratio $\Delta/t$ of the gap to the electronic bandwidth. We use two semi-infinite, half-filled tight-binding chains with hopping $t$ and real $s$-wave gap $\Delta$. A single bond $t_Je^{i\phi/2}$ couples them. The transmission of this contact at the band center is
\begin{equation}
\tau=\frac{4x}{(1+x)^2},\qquad x=(t_J/t)^2.
\label{eq:tau}
\end{equation}
For $\Delta\ll t$ the model describes a short single-channel contact of transmission $\tau$~\cite{Beenakker1991,Cuevas1996}. The vertex acts only on the two contact sites. Equation~(\ref{eq:qfi_bdg}) can therefore be written with the $4\times4$ spectral function of the contact, $A(E)=(i/2\pi)[G^R(E)-G^A(E)]$ (two sites $\times$ Nambu),
\begin{equation}
F^{(0)}=4\int_{-\infty}^{0}\!dE\int_0^{\infty}\!dE'\,\frac{\Tr[o\,A(E)\,o\,A(E')]}{(E'-E)^2}.
\label{eq:Fgf}
\end{equation}
The contact Green's function follows exactly from Dyson's equation and the surface Green's function of a semi-infinite BCS chain, $g(E)=f(E)(E+\Delta\tau_x)$. Here $f=g_N(\Omega)/\Omega$ with $\Omega^2=E^2-\Delta^2$, and $g_N$ is the normal-state surface Green's function (SM, Sec.~S5). The spectral function has Andreev poles at $\pm E_A$ and a continuum at $|E|>\Delta$. This splits Eq.~(\ref{eq:Fgf}) into Andreev-pair ($F_{\rm AA}$), Andreev--continuum ($F_{\rm Ac}$), and continuum--continuum ($F_{\rm cc}$) parts [Fig.~\ref{fig:schematic}(c)]. We evaluate the energy integrals after a change of variables that removes the square-root singularities at the gap and band edges. The spectral sum rule then holds to $2\times10^{-14}$. The results agree with exact diagonalization of finite chains ($N_L=300$) to all digits in Table~\ref{tab:decomp}. Figure~\ref{fig:micro} shows $F^{(0)}(\phi)$ and its parts for $\tau=0.5$, $0.9$, and $0.99$.

\subsection{Andreev-pair matrix elements}
In the wide-band limit the contact hosts one pair of Andreev levels at $\pm E_A$, with $E_A=\Delta\sqrt{1-\tau\sin^2(\phi/2)}$~\cite{Beenakker1991} [Fig.~\ref{fig:schematic}(b),(c)]. Let $\ket{g}$ be the ground state and $\ket{e}$ the even-parity state with the Andreev pair excited (energy $2E_A$). The residues of the contact Green's function give the bound-state amplitudes on the contact sites. Lattice sums of the lead Green's functions give the charge imbalance (SM, Sec.~S5). We find
\begin{subequations}\label{eq:pairel}
\begin{align}
|\bra{e}\partial_\phi H_t\ket{g}|&=\sqrt{1-\tau}\,(\Delta^2-E_A^2)/2E_A,\label{eq:pairel_t}\\
|\bra{e}Q\ket{g}|&=\sqrt{1-\tau}/4,\label{eq:pairel_q}\\
|\bra{e}\partial_\phi H_p\ket{g}|&=\sqrt{1-\tau}\,\Delta^2/2E_A.\label{eq:pairel_p}
\end{align}
\end{subequations}
The Andreev-pair contribution to the QFI is therefore
\begin{equation}
F_{\rm pair}=\frac{(1-\tau)(\Delta^2-E_A^2)^2}{4E_A^4}=\Big(1-\frac{E_A^2}{\Delta^2}\Big)^2F_{\rm pair}^{(A)}.
\label{eq:Fpair}
\end{equation}
Here $F^{(A)}_{\rm pair}=(1-\tau)\Delta^4/4E_A^4$ is the QFI of the simplest two-level Andreev Hamiltonian, $H_A(\phi)=\Delta[\cos(\phi/2)\sigma_z+\sqrt{1-\tau}\sin(\phi/2)\sigma_x]$~\cite{IvanovFeigelman1999}. Its phase derivative has the pairing-gauge matrix element (\ref{eq:pairel_p}).

The discrepancy has a straightforward origin. $H_A$ is written in a basis related to the phases of the order parameters, that is, in the pairing gauge. Its phase derivative therefore contains two terms. One is the current matrix element (\ref{eq:pairel_t}). The other, $2E_A|\bra{e}Q\ket{g}|$, comes from the charge imbalance between the electrodes through Eq.~(\ref{eq:vertex_me}). The two add coherently,
\begin{equation}
|\bra{e}\partial_\phi H_p\ket{g}|=|\bra{e}\partial_\phi H_t\ket{g}|+2E_A|\bra{e}Q\ket{g}|.
\label{eq:coherent}
\end{equation}
With Eqs.~(\ref{eq:pairel_t}) and (\ref{eq:pairel_q}) this reproduces Eq.~(\ref{eq:pairel_p}). Symmetry fixes the relative phase of the two terms. Consider a junction that is invariant under the inversion $P$ exchanging the electrodes. Then the antiunitary operator $PK$ commutes with $H_t(\phi)$ for every $\phi$, where $K$ is complex conjugation in a real orbital basis. In eigenstates invariant under $PK$, $O_{eg}$ is real. $Q_{eg}$ is odd under $P$ and therefore imaginary. The two terms in Eq.~(\ref{eq:vertex_me}) are thus either in phase or in antiphase. The explicit wide-band amplitudes select the former (SM, Sec.~S5). Exact diagonalization of long chains shows that the addition stays coherent at finite bandwidth. For $\Delta/t=0.02$ and $\tau=0.9$ we find $0.44591+0.05409=0.50000$ (in units of $\Delta$) at $\phi=\pi$ and $0.01429+0.15370=0.16799$ at $\phi=0.2\pi$ [Fig.~\ref{fig:vertex}(b)].

Equation~(\ref{eq:Fpair}) is consistent with two earlier theories of the microwave response. The strength of the Andreev-pair line obtained by Kos, Nigg, and Glazman~\cite{Kos2013} reproduces it through Eq.~(\ref{eq:sumrules}). Zazunov \emph{et al.}~\cite{Zazunov2003,Zazunov2005} derived a two-level Hamiltonian that differs from $H_A$ by a phase factor with the exponent $\sqrt{1-\tau}\,\phi/2$. The factor follows from the charge neutrality of the electrodes. It does not change the spectrum, but it is needed for the correct current operator. The QFI of their Hamiltonian is exactly $F_{\rm pair}$, because the phase factor removes the charge-imbalance term from the phase derivative (SM, Sec.~S5). The overestimate therefore appears only when the QFI, or any other measure of the quantum geometry, is computed from the eigenstates of $H_A$. It is controlled by $E_A^2/\Delta^2$ and therefore disappears when the gap greatly exceeds the Andreev energies, as in effective models of Andreev states derived in the large-gap limit~\cite{KleesPRL2020,KleesPRB2021}. The ratio $F^{(A)}_{\rm pair}/F_{\rm pair}=[\tau\sin^2(\phi/2)]^{-2}$ equals $\tau^{-2}$ at $\phi=\pi$. It diverges as $\phi\to0$, where the physical matrix element vanishes as $\phi^2$ while the Andreev level merges with the continuum. At $\tau=0.9$ the two-level Hamiltonian overestimates the pair QFI by $51\%$ at $\phi=0.8\pi$ and by an order of magnitude at $\phi=0.4\pi$ (Table~\ref{tab:decomp}). Maps of the exact solution at $\Delta/t=0.005$ give overestimates by factors of 4--16 at $\tau=0.5$, 1.3--4.9 at $\tau=0.9$, and 1.0--4.0 at $\tau=0.99$ for $\phi\geq\pi/2$ (SM, Sec.~S6).

\subsection{Finite bandwidth}
\begin{figure*}[t]
\includegraphics[width=\textwidth]{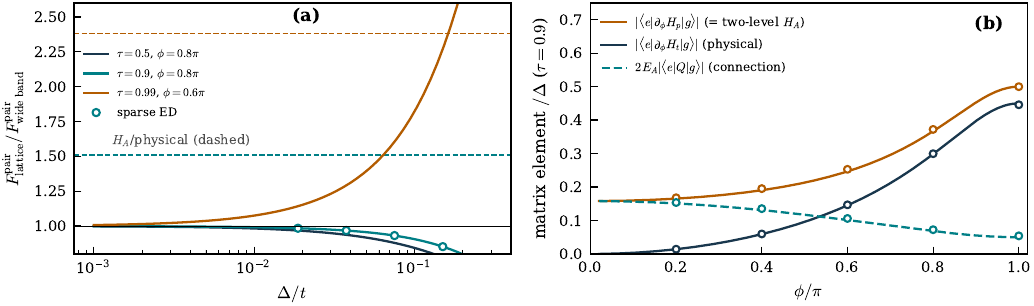}
\caption{\textbf{Andreev-pair matrix elements at finite bandwidth.} (a) Pair QFI of the chain model, Eq.~(\ref{eq:lattvertex}), relative to the wide-band result (\ref{eq:Fpair}), as a function of $\Delta/t$ (lines). Circles show sparse exact diagonalization for $\tau=0.9$. Dashed lines show the ratio $[\tau\sin^2(\phi/2)]^{-2}$ between the two-level and the physical results. (b) Pairing-gauge matrix element at $\tau=0.9$, split into the current matrix element (\ref{eq:pairel_t}) and the charge-imbalance term $2E_A|Q_{eg}|$ from Eq.~(\ref{eq:pairel_q}). Their sum, Eq.~(\ref{eq:coherent}), equals the matrix element of $\partial_\phi H_A$. Symbols show chains with $\Delta/t=0.02$ and $N_L=4000$.}
\label{fig:vertex}
\end{figure*}

For arbitrary $\Delta/t$ the bound-state energy and residues still have closed forms (SM, Sec.~S5). Let $p(\kappa)=[\sqrt{\kappa^2+4t^2}-\kappa]/2t^2$, $\gamma(\kappa)=t_Jp(\kappa)$, and $\rho(\kappa)=(1-\gamma^2)/(1+\gamma^2)$. The Andreev energy solves
\begin{equation}
E_A^2=\Delta^2\big[\cos^2(\phi/2)+\rho(\kappa_A)^2\sin^2(\phi/2)\big],
\label{eq:lattEA}
\end{equation}
with $\kappa_A=\sqrt{\Delta^2-E_A^2}$. The current matrix element is
\begin{gather}
|\bra{e}\partial_\phi H_t\ket{g}|=Z_A\,\rho(\kappa_A)\frac{\Delta^2-E_A^2}{2E_A},\label{eq:lattvertex}\\
Z_A^{-1}=1+\Delta^2\sin^2(\phi/2)\,\rho(\kappa_A)\rho'(\kappa_A)/\kappa_A.\nonumber
\end{gather}
The factor $Z_A$ accounts for the energy dependence of the effective transmission $1-\rho(\kappa)^2$. In the wide-band limit $\rho\to\sqrt{1-\tau}$ and $Z_A\to1$, and Eq.~(\ref{eq:pairel_t}) is recovered. Equation~(\ref{eq:lattvertex}) agrees with sparse exact diagonalization of chains of up to $4\times10^3$ sites to $3\times10^{-15}$. Typical values are $Z_A=0.980$, $0.964$, and $0.995$ for $(\Delta/t,\tau,\phi/\pi)=(0.15,0.9,0.6)$, $(0.15,0.5,1)$, and $(0.075,0.99,0.8)$. The lattice pair QFI approaches Eq.~(\ref{eq:Fpair}) linearly in $\Delta/t$ [Fig.~\ref{fig:vertex}(a)]. At $\tau=0.9$ and $\phi=0.8\pi$ the ratios are $0.853$, $0.932$, $0.968$, and $0.985$ for $\Delta/t=0.15$, $0.075$, $0.0375$, and $0.01875$. For $\tau\to1$ the approach is slower, because the finite bandwidth changes the effective transmission $1-\rho^2$ at the Andreev energy.

\begin{table*}[t]
\caption{\textbf{Decomposition of the ground-state QFI.} Chain model at $\Delta/t=0.15$, split into Andreev-pair, Andreev--continuum, and continuum--continuum parts. The table compares the result with exact diagonalization (ED) of finite chains ($N_L=300$), with the wide-band pair result (\ref{eq:Fpair}), and with the result $F^{(A)}_{\rm pair}$ of the two-level Hamiltonian.}
\label{tab:decomp}
\begin{ruledtabular}
\begin{tabular}{ccccccccc}
$\tau$ & $\phi/\pi$ & $F^{(0)}$ & $F_{\rm AA}$ & $F_{\rm Ac}$ & $F_{\rm cc}$ & $F^{(0)}$ (ED) & $F_{\rm pair}$, Eq.~(\ref{eq:Fpair}) & $F^{(A)}_{\rm pair}$\\
\hline
0.5 & 0.4 & 0.0965 & 0.0049 & 0.0198 & 0.0718 & 0.0965 & 0.0055 & 0.1827\\
0.5 & 1.0 & 0.2144 & 0.0936 & 0.0514 & 0.0693 & 0.2144 & 0.1250 & 0.5000\\
0.9 & 0.4 & 0.2153 & 0.0057 & 0.0468 & 0.1628 & 0.2153 & 0.0051 & 0.0527\\
0.9 & 0.8 & 0.6612 & 0.4085 & 0.1040 & 0.1486 & 0.6612 & 0.4792 & 0.7231\\
0.9 & 1.0 & 1.4971 & 1.2272 & 0.1230 & 0.1470 & 1.4971 & 2.0250 & 2.5000\\
0.99 & 0.4 & 0.2801 & 0.0013 & 0.0599 & 0.2189 & 0.2801 & 0.0007 & 0.0058\\
0.99 & 1.0 & 8.0740 & 7.7208 & 0.1564 & 0.1968 & 8.0740 & 24.5025 & 25.0000%

\end{tabular}
\end{ruledtabular}
\end{table*}

\subsection{Quasiparticle continuum and high-frequency behavior}\label{sec:uv}
\begin{figure*}[t]
\includegraphics[width=\textwidth]{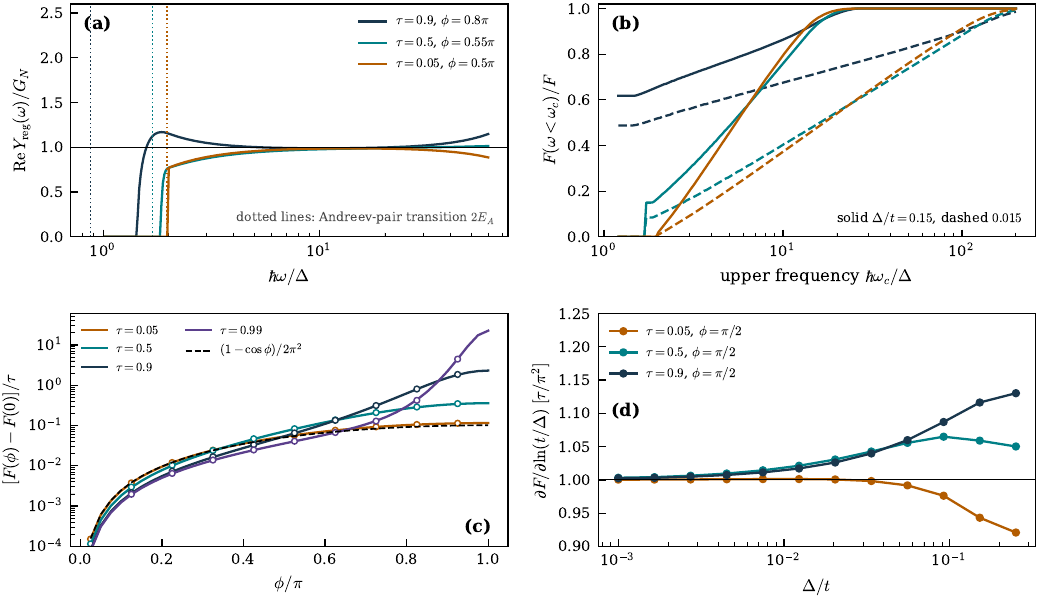}
\caption{\textbf{Frequency structure of the phase QFI.} Exact solution with semi-infinite leads. (a) $\re Y_{\rm reg}(\omega)/G_N$ at $\Delta/t=0.02$ for contact ($\tau=0.9$, $\phi=0.8\pi$), intermediate ($\tau=0.5$, $\phi=0.55\pi$), and tunnel ($\tau=0.05$, $\phi=\pi/2$) junctions. Dotted lines mark the Andreev-pair transition. (b) Fraction of $F^{(0)}$ carried by transitions below $\omega_c$, for $\Delta/t=0.15$ (solid) and $0.015$ (dashed). (c) Phase modulation $[F(\phi)-F(0)]/\tau$ at $\Delta/t=0.01$ (lines) and $0.003$ (circles). The dashed line is the tunnel limit (\ref{eq:tunnel}). (d) Slope $\partial F/\partial\ln(t/\Delta)$ in units of $\tau/\pi^2$.}
\label{fig:spectrum}
\end{figure*}

The Andreev pair dominates only in the contact regime near $\phi=\pi$. At $\tau=0.9$ and $\phi=0.8\pi$ it carries $62\%$ of $F^{(0)}$ for $\Delta/t=0.15$ and $50\%$ for $\Delta/t=0.02$. In the tunnel regime ($\tau=0.05$, $\phi=\pi/2$) it carries less than $2\%$. Figure~\ref{fig:spectrum}(a) shows why. Above $2\Delta$, $\re Y$ approaches the normal-state conductance $G_N=g_Ne^2/\pi\hbar$, with $g_N=\tau$ for a single channel. Because the QFI weights the absorption by $1/\omega$, Eq.~(\ref{eq:sumrules}), a constant $\re Y$ adds the same amount, $(g_N/\pi^2)\ln10$, for each decade of frequency up to the electrode bandwidth [Fig.~\ref{fig:spectrum}(b) and Table~\ref{tab:partial}].

This behavior can be made precise. Suppose that below the bandwidth $\Lambda$ the admittance depends on $\omega$ only through $\hbar\omega/\Delta$. Suppose also that it approaches $G_N$ for $\Delta\ll\hbar\omega\ll\Lambda$, with corrections that are integrable against $d\omega/\omega$, and that a profile independent of $\Delta$ and $\phi$ cuts it off at $\Lambda$. Splitting the $\omega^{-1}$ moment at an intermediate frequency $\Delta\ll\hbar\omega_*\ll\Lambda$ then gives (SM, Sec.~S6)
\begin{equation}
F^{(0)}(\phi)=\frac{g_N}{\pi^2}\ln\frac{\Lambda}{\Delta}+C_{\rm UV}+f_\tau(\phi)+o(1).
\label{eq:uv}
\end{equation}
Here $C_{\rm UV}$ does not depend on $\phi$, and $f_\tau(\phi)$ does not depend on the band structure. To lowest order in the transmission, second-order perturbation theory in $t_J$ gives (SM, Sec.~S6)
\begin{equation}
f_\tau(\phi)-f_\tau(0)=\frac{\tau}{\pi^2}J(1-\cos\phi)=\frac{2E_J}{\pi^2\Delta}(1-\cos\phi),
\label{eq:tunnel}
\end{equation}
with $J=\int_0^\infty\!\!\int_0^\infty du\,dv\,(\cosh u+\cosh v)^{-2}=\int_0^\infty sK_0(s)^2ds=\frac12$. Here $E_J=g_N\Delta/4$ is the Ambegaokar--Baratoff Josephson energy~\cite{AmbegaokarBaratoff1963}.

The exact solution confirms these results. The slope $\partial F^{(0)}/\partial\ln(t/\Delta)$ approaches $\tau/\pi^2$ to within $0.1$--$0.6\%$ for $\Delta/t\leq4\times10^{-3}$ [Fig.~\ref{fig:spectrum}(d)]. The second-order expression $F^{(0)}=t_J^2(A_0-A_1\cos\phi)$ reproduces the exact QFI to $2.5\times10^{-5}$ at $t_J=0.004t$, with $A_1t^2\pi^2/4=0.49999$ at $\Delta/t=10^{-3}$. The modulation $[F(\pi)-F(0)]/\tau$ converges as $\Delta/t\to0$. At $\Delta/t=0.003$ it equals $0.1156$, $0.365$, $2.37$, and $24.2$ for $\tau=0.05$, $0.5$, $0.9$, and $0.99$ [Fig.~\ref{fig:spectrum}(c)], and it approaches $1/\pi^2$ for $\tau\to0$. The limit $\Delta/t\to0$ also follows from the published admittance of a short contact~\cite{Kos2013}. It gives $0.1159$, $0.368$, $2.40$, and $24.9$, and the chain model approaches these values linearly in $\Delta/t$ (SM, Sec.~S6). The modulation converges quickly with frequency. Transitions below $4\Delta$ carry $97\%$ of it at $\tau=0.9$ and $\phi=0.8\pi$, and $67\%$ in the tunnel limit (lower part of Table~\ref{tab:partial}).

The logarithm has a simple physical origin. In the normal state, $H_t(\phi)=e^{-i\phi N_R/2}H_t(0)e^{i\phi N_R/2}$, so $F=\Var(N_R)$. The QFI then equals the fluctuations of the charge transferred between the two Fermi seas, which grow logarithmically with system size~\cite{KlichLevitov2009}. In the superconductor, electron--hole excitations need at least the energy $2\Delta$, so charge fluctuations below this energy are suppressed. The logarithm is then cut off at $\Delta$ instead of the inverse system size, which gives the term $\ln(\Lambda/\Delta)$ in Eq.~(\ref{eq:uv}). The logarithmic term thus exists even in the normal state, where no equilibrium property depends on $\phi$. It measures how many electron--hole pairs a sudden phase step creates, not how an equilibrium property changes with $\phi$. Consistently, at $\tau=0.9$ and $\phi=\pi/2$ the weight of $F$ below $4\Delta$ falls from $0.27$ to $0.12$ as $\Delta/t$ decreases from $0.15$ to $0.005$ (SM, Sec.~S6). Three-dimensional contacts confirm the prefactor. Their logarithmic slope equals $g_N/\pi^2$ to within about $2\%$ (SM, Sec.~S11).

\begin{table}[b]
\caption{\textbf{Spectral distribution of the QFI.} Upper part: fraction of $F^{(0)}$ carried by transitions below $\hbar\omega_c$. Lower part: fraction of the phase dependence $\delta F=F^{(0)}(\phi)-F^{(0)}(0)$ carried by the same transitions. Exact solution with semi-infinite leads. The last row is the tunnel limit for $\Delta/t\to0$, which holds for every $\phi$.}
\label{tab:partial}
\begin{ruledtabular}
\begin{tabular}{ccccccc}
$\Delta/t$ & $\tau$, $\phi$ & $F^{(0)}$ & $2.5\Delta$ & $4\Delta$ & $8\Delta$ & $16\Delta$\\
\hline
0.15 & 0.9, $0.8\pi$ & 0.6612 & 0.69 & 0.75 & 0.83 & 0.94\\
0.15 & 0.5, $0.55\pi$ & 0.1178 & 0.24 & 0.40 & 0.67 & 0.94\\
0.15 & 0.05, $0.5\pi$ & 0.0092 & 0.12 & 0.34 & 0.69 & 0.96\\
0.015 & 0.9, $0.8\pi$ & 0.9710 & 0.54 & 0.59 & 0.65 & 0.72\\
0.015 & 0.5, $0.55\pi$ & 0.2426 & 0.13 & 0.22 & 0.36 & 0.50\\
0.015 & 0.05, $0.5\pi$ & 0.0208 & 0.05 & 0.16 & 0.32 & 0.49\\
\hline
$\Delta/t$ & $\tau$, $\phi$ & $\delta F$ & $2.5\Delta$ & $4\Delta$ & $8\Delta$ & $16\Delta$\\
\hline
0.005 & 0.9, $0.8\pi$ & 0.5693 & 0.93 & 0.97 & 0.99 & 1.00\\
0.005 & 0.5, $0.55\pi$ & 0.0473 & 0.65 & 0.84 & 0.96 & 0.99\\
0.005 & 0.05, $0.5\pi$ & 0.0027 & 0.35 & 0.70 & 0.91 & 0.97\\
$\to0$ & $\to0$, any & $\to0$ & 0.30 & 0.67 & 0.90 & 0.97%

\end{tabular}
\end{ruledtabular}
\end{table}

\section{Finite temperature and parity}\label{sec:thermal}
At finite temperature the junction is in a mixture $\rho=\sum_np_n\ket{n}\bra{n}$. Its QFI has two parts (SM, Sec.~S2). One comes from the change of the eigenstates with $\phi$, and the other from the change of the occupation probabilities $p_n$ with $\phi$,
\begin{gather}
F=F_{\rm eig}+F_{\rm pop},\quad F_{\rm eig}=4\!\!\sum_{E_m>E_n}\!\frac{(p_n-p_m)^2}{p_n+p_m}\frac{|O_{mn}|^2}{E_{mn}^2},\label{eq:contrast}\\
F_{\rm pop}=\sum_n(\partial_\phi p_n)^2/p_n,\nonumber
\end{gather}
with $E_{mn}=E_m-E_n$. The net absorption, in contrast, is proportional to the population difference of the two states involved in each transition. The $\omega^{-1}$ moment of the measured $\re Y$ gives
\begin{equation}
F_{\rm abs}\equiv\frac{\hbar}{\pi e^2}m_{-1}=4\sum_{E_m>E_n}(p_n-p_m)\frac{|O_{mn}|^2}{E_{mn}^2}.
\label{eq:Fabs}
\end{equation}
When lower levels are more populated, as in thermal equilibrium, $(p_n-p_m)^2/(p_n+p_m)\leq p_n-p_m$ holds term by term. Hence $F_{\rm eig}\leq F_{\rm abs}$. Equality holds only if every transition has either full or vanishing population contrast $(p_n-p_m)/(p_n+p_m)$. For a Gibbs state the contrast is $\tanh(\beta E_{mn}/2)$, and $F_{\rm pop}=\beta^2\Var_p(O_{nn})$. For BdG thermal states, Eq.~(\ref{eq:contrast}) reduces to single-particle sums with Fermi functions $f_a$,
\begin{gather}
F_{\rm eig}=2\!\sum_{a\neq b}\!(f_a-f_b)\tanh\!\frac{\beta(\varepsilon_b-\varepsilon_a)}{2}\frac{|o_{ab}|^2}{(\varepsilon_a-\varepsilon_b)^2},\label{eq:gausT}\\
F_{\rm pop}=\beta^2\textstyle\sum_af_a(1-f_a)o_{aa}^2,\nonumber
\end{gather}
in agreement with the result for fermionic Gaussian states~\cite{Carollo2018}. Equation~(\ref{eq:gausT}) agrees with many-body calculations to $10^{-7}$ in both gauges (SM, Sec.~S13). Suppose that the parity of the junction is conserved on the time scale of the measurement. Then $\rho=p_e\rho_e\oplus p_o\rho_o$, where $p_e$ and $p_o$ are the probabilities of even and odd fermion parity, and
\begin{equation}
F=\frac{(\partial_\phi p_e)^2}{p_ep_o}+p_eF[\rho_e]+p_oF[\rho_o].
\label{eq:parity}
\end{equation}
Parity-resolved measurements thus access $F[\rho_e]$ and $F[\rho_o]$ separately.

\begin{figure*}[t]
\includegraphics[width=\textwidth]{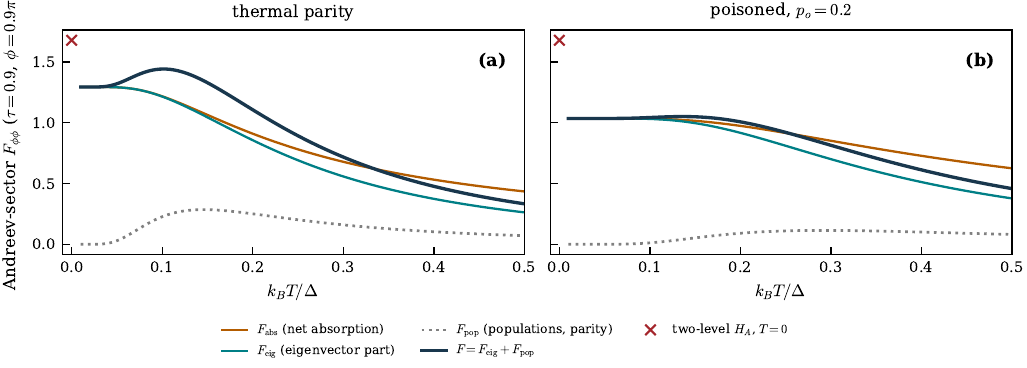}
\caption{\textbf{Temperature dependence of the Andreev-level QFI.} Andreev levels at $\tau=0.9$ and $\phi=0.9\pi$. Shown are the absorption estimate $F_{\rm abs}$, the eigenstate part $F_{\rm eig}$, the population part $F_{\rm pop}$ (including parity), and the total QFI. (a) Thermal parity. (b) Fixed poisoning probability $p_o=0.2$. The cross marks the result of the two-level Hamiltonian at $T=0$.}
\label{fig:thermal}
\end{figure*}

Figure~\ref{fig:thermal} applies these results to the Andreev levels at $\tau=0.9$ and $\phi=0.9\pi$. There the ground-state pair QFI is $1.294$, while the two-level Hamiltonian gives $1.679$. With thermal parity at $k_BT=2\Delta/15$, the odd-parity probability is $p_o=0.127$. We find $F_{\rm abs}=1.119$, $F_{\rm eig}=1.107$, and $F_{\rm pop}=0.282$, so $F=1.389$ exceeds the ground-state value. The reason is that $E_A$ depends on $\phi$. The Boltzmann weights of the Andreev states therefore change with $\phi$, and measuring the occupations also gives information about the phase. For a fixed poisoning probability $p_o=0.2$, $F_{\rm pop}$ drops to $0.037$ and $F=1.051$. At $k_BT=0.4\Delta$ the absorption estimate $F_{\rm abs}=0.532$ exceeds the QFI $F=0.477$. The thermal state of the full chain, which includes the continuum, behaves in the same way (SM, Table~S2). 

A driven junction is not in equilibrium, and its QFI depends on the detuning of the drive. We consider a steady state with relaxation and quasiparticle poisoning (SM, Sec.~S12). When the drive is exactly resonant with the Andreev transition, a small shift of the level does not change the populations to first order. The absorption estimate then exceeds the QFI by up to $12.5\%$ of $F_{\rm pair}$. A detuned drive behaves differently. The populations then follow the distance between the drive and the level, and therefore $\phi$. When the line is much narrower than $\Delta$, a detuning of a fraction of the linewidth can make the QFI larger than the absorption estimate by orders of magnitude.

Junctions with a normal region add a new effect. A thermally occupied Andreev level close to zero energy can dominate $F$. Its energy changes strongly with $\phi$, so its occupation probability does too. In a grand-canonical state, $F$ then reaches up to 61 times its ground-state value, with the population term carrying up to $98\%$ of $F$. Most of this enhancement comes from parity switching, the first term of Eq.~(\ref{eq:parity}). If quasiparticle poisoning is slow, the parity is fixed. The enhancement then falls to at most 31 in the even sector and stays below 2.1 in the odd sector (SM, Sec.~S10).

\section{Charge counting}\label{sec:counting}
Shot-noise and counting-statistics measurements record the transferred charge, not the full quantum state~\cite{LevitovLesovik1993,Thupakula2022,Ohnmacht2023}. Suppose the junction and the detector end in the state $\ket{\Psi(\lambda)}=\sum_k\sqrt{p_k}e^{i\chi_k}\ket{k}$. The orthonormal states $\ket{k}$ label the counting outcomes, and $\lambda$ is the parameter of interest. The QFI of this state separates as
\begin{equation}
F_{\rm out}=\mathcal I_{\rm count}+4\Var_p(\partial_\lambda\chi),\qquad \mathcal I_{\rm count}=\sum_k\frac{(\partial_\lambda p_k)^2}{p_k}.
\label{eq:counting}
\end{equation}
The first term is the Fisher information of the counting distribution. It measures how much the probabilities of the outcomes change with $\lambda$. The second term measures how much the quantum phases $\chi_k$ of the outcomes change with $\lambda$. A measurement that records only the outcome $k$ cannot see these phases (SM, Sec.~S8). Counting statistics therefore give only a lower bound on $F_{\rm out}$, and this bound can be far from tight.

Consider resonant Andreev reflection through a level $\varepsilon_0$ with electron and hole tunneling rates $\Gamma_e$ and $\Gamma_h$. We find
\begin{equation}
\mathcal I_{\rm count}=\frac{4\Gamma_e\Gamma_h\delta^2}{D^2[\delta^2+(\Gamma_h-\Gamma_e)^2/4]},\qquad F_{\rm out}=\frac{4\Gamma_e\Gamma_h}{D^2},
\label{eq:resonance}
\end{equation}
with $\delta=\varepsilon-\varepsilon_0$ and $D=\delta^2+(\Gamma_e+\Gamma_h)^2/4$. At resonance the Andreev reflection probability is at its maximum, so it does not change to first order when the level moves. For $\Gamma_e\neq\Gamma_h$ the counting information therefore vanishes there. The phase of the reflected amplitude, in contrast, changes fastest at resonance, so the output state is most sensitive there [Fig.~\ref{fig:counting}(a)]. Coarse graining loses further information. Consider a sequence of single and double charge transfers (SM, Sec.~S8). The record of individual events carries a Fisher information of $64.6$. The total transferred charge carries only $1.60$. A Gaussian description by mean current and noise assigns $1.69$ and so overestimates the latter. Noise spectroscopy of subgap states therefore constrains $\mathcal I_{\rm count}$, not the QFI. The full counting statistics of a voltage-biased normal-metal--superconductor contact makes the point clearly. Its charge distribution does not depend on the superconducting phase at all. Yet every Andreev-reflected quasiparticle carries this phase in its amplitude. The phase becomes observable only relative to a second superconducting contact, as in a phase-biased junction (SM, Sec.~S12).

\section{Phase fluctuations of the biasing loop}\label{sec:loop}
\begin{figure*}[t]
\includegraphics[width=\textwidth]{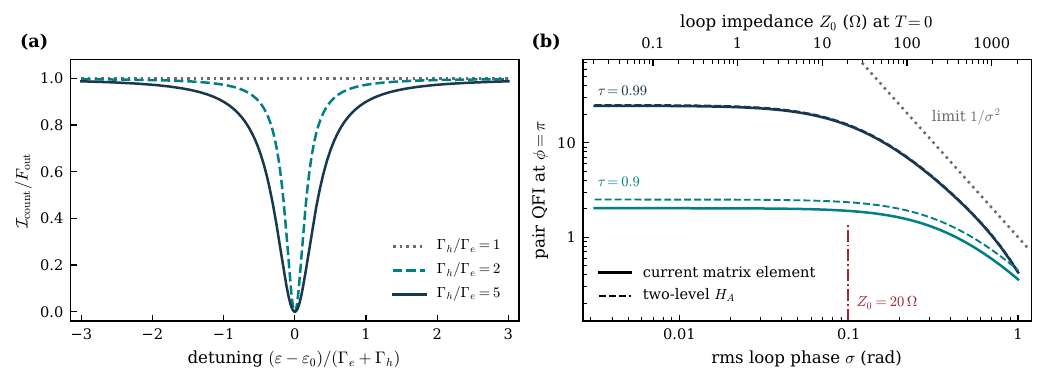}
\caption{\textbf{Information lost by charge counting and by loop fluctuations.} (a) Fraction of the output-state QFI captured by charge counting for resonant Andreev reflection, Eq.~(\ref{eq:resonance}). (b) Pair QFI at $\phi=\pi$ as a function of the root-mean-square (rms) loop phase $\sigma$ (bottom axis) and of the loop impedance at $T=0$ (top axis). Solid lines use the current matrix element, and dashed lines use the two-level Hamiltonian $H_A$. The dotted line is the limit $1/\sigma^2$ that slow fluctuations set for any junction. The dash-dotted line marks $Z_0=20\,\Omega$.}
\label{fig:counting}
\end{figure*}

The loop fixes the phase only up to fluctuations. Suppose the loop imposes $\phi+\delta$, where $\delta$ is Gaussian with variance $\sigma^2$ and varies slowly compared with $\hbar/2E_A$. The junction is then described by $\bar\rho(\phi)=\int d\delta\,p_\sigma(\delta)\rho(\phi+\delta)$. Because the QFI is convex, $F[\bar\rho]\leq\int d\delta\,p_\sigma(\delta)F[\rho(\phi+\delta)]$. Slow fluctuations also set a limit that does not depend on the junction. The state $\bar\rho$ depends on $\phi$ only through the Gaussian variable $\phi+\delta$, so $F[\bar\rho]\leq1/\sigma^2$ [Fig.~\ref{fig:counting}(b) and SM, Sec.~S9]. For a loop mode with impedance $Z_0=\sqrt{L_{\rm loop}/C}$ and frequency $\omega_0=1/\sqrt{L_{\rm loop}C}$ [Fig.~\ref{fig:schematic}(a)],
\begin{equation}
\sigma^2=\frac{\pi Z_0}{R_Q}\coth\frac{\hbar\omega_0}{2k_BT},\qquad R_Q=\frac{h}{4e^2}.
\label{eq:loopvar}
\end{equation}
Near $\phi=\pi$ the pair QFI has a peak of height $\approx\tau^2/4(1-\tau)$ and width $\approx2\sqrt{(1-\tau)/\tau}$. The peak can be resolved only if $\sigma\ll\sqrt{1-\tau}$. For $\tau=0.99$, $\sigma=0.1$ ($Z_0=20.5\,\Omega$ at $T=0$) reduces the pair QFI at $\phi=\pi$ from $24.5$ to $15.1$. For $\sigma=0.3$ ($185\,\Omega$) it drops to $4.6$ [Fig.~\ref{fig:counting}(b)].

Temperature tightens this requirement. For $k_BT\gg\hbar\omega_0$, Eq.~(\ref{eq:loopvar}) becomes $\sigma^2=(2e/\hbar)^2L_{\rm loop}k_BT$ and no longer depends on the capacitance. A loop of $0.2$\,nH then has $\sigma=0.04$ at $50$\,mK and $0.16$ at $1$\,K. A loop of $1.5$\,nH has $\sigma=0.10$ and $0.44$. To keep $\sigma\leq0.1$, the product $L_{\rm loop}T$ must stay below $80$\,pH\,K. The inductance of a loop is of the order of $\mu_0\approx1.3$\,pH per micrometer of its size. The loop must therefore be small and close to the tip, or the experiment must run at millikelvin temperature. Atomic contacts have already been phase biased in small on-chip loops~\cite{DellaRocca2007,Bretheau2013,Janvier2015}. Josephson STM junctions usually sit in high-impedance environments and operate in the phase-diffusive regime~\cite{Naaman2001,Jack2016,Ast2016,IngoldNazarov1992}. Phase biasing through a low-impedance loop is therefore a prerequisite for the physics discussed here. The assumption of slow fluctuations holds well for Pb or Nb electrodes. For them $2E_A/h$ stays above $60$\,GHz even at $\tau=0.99$ and $\phi=\pi$, far above loop resonances in the gigahertz range. It becomes restrictive only for small-gap electrodes such as Al close to perfect transmission.

The loop must also be stable. Near $\phi=\pi$ the Andreev ground-state energy $-E_A(\phi)$ has a large negative curvature. This curvature acts as a negative inductance $L_A$ in parallel with the loop, $L_A^{-1}=-(2e/\hbar)^2\partial_\phi^2E_A$. The loop potential stays single-welled only if $L_{\rm loop}<|L_A|$. This is the well-known condition for a superconducting ring with a weak link to respond to the flux without hysteresis~\cite{RifkinDeaver1976}, applied to a single Andreev level. A quantized treatment of the loop mode confirms it (SM, Sec.~S12). At $\phi=\pi$, $|L_A|=(\hbar/2e)^2\,4\sqrt{1-\tau}/\tau\Delta$. This is about $1.5$\,nH for Al and $0.2$\,nH for Pb at $\tau=0.99$. For larger loop inductances the loop has two stable phase states, and the phase difference across the junction is not fixed by the flux. Within the bound, the Gaussian average above applies for $E_A'\phi_{\rm zpf}\ll\hbar\omega_0\ll2E_A$, with $\phi_{\rm zpf}^2=\pi Z_0/R_Q$. The limit $1/\sigma^2$ holds under the same conditions. It can be exceeded close to the stability bound, where the junction softens the loop, and for loop modes faster than the Andreev transition (SM, Sec.~S12).

\section{Experimental implications}\label{sec:experiment}
These results suggest how to bound the phase QFI of a real junction, and how to measure its phase dependence, in a few steps. First, the loop resonance gives $Z_0$, $\omega_0$, and $L_{\rm loop}$. Equation~(\ref{eq:loopvar}) then gives the phase uncertainty $\sigma$ at the temperature of the experiment. Near $\phi=\pi$ one needs $\sigma\ll\sqrt{1-\tau}$ and $L_{\rm loop}<|L_A|$. Second, one measures $\re Y(\omega)$ up to $\omega_c$ at several values of the flux. Such a measurement extends early rf-impedance experiments on point contacts in superconducting rings~\cite{RifkinDeaver1976} to frequencies above the gap. The absorption of the circuit without the junction must be subtracted. Each spectrum gives the lower bound $F_<$ of Eq.~(\ref{eq:window}). The change of the spectrum with flux gives the phase dependence $F(\phi)-F(0)$. The band-limited gap bound provides a consistency check on the observed Andreev transition. The low-frequency Josephson inductance $L_J(\phi)$ gives an independent value of the transmission. Third, at finite temperature the measured $\omega^{-1}$ moment equals $F_{\rm abs}$, an upper bound on $F_{\rm eig}$ in thermal equilibrium. The population part requires independent knowledge of the level occupations and the parity, for instance from parity-resolved readout. Finally, measured spectra should be compared with the current matrix elements, Eqs.~(\ref{eq:pairel_t}) and (\ref{eq:lattvertex}), not with the eigenstates of $H_A$.

The gap sets the frequency range. The continuum starts at $2\Delta/h$, which is about 90\,GHz for Al, 650\,GHz for Pb, and 730\,GHz for Nb. Microwave spectroscopy therefore reaches the Andreev-pair line and the edge of the continuum in Al. In Pb and Nb the continuum lies in the terahertz range. Only the Andreev-pair line of a highly transparent contact comes lower, to about 65 and 73\,GHz at $\tau=0.99$ and $\phi=\pi$.

For STM junctions two regimes emerge. Tunnel junctions ($\tau\ll1$) have a small QFI dominated by the continuum. Its phase dependence is universal and set by $E_J/\Delta$, Eq.~(\ref{eq:tunnel}). Observing it requires admittance data over a broad band, from $2\Delta$ to about $8\Delta$. In atomic point contacts formed with the tip ($\tau\to1$), most of the phase-dependent QFI comes from the Andreev-pair transition near $\phi=\pi$. There the physical matrix element (\ref{eq:pairel_t}) must be used, and the impedance of the loop sets the limit. A realistic apex behaves as a sum over its channels for the phase-dependent part of $F$. Exact three-dimensional models of apices with one, three, and five atoms reproduce the logarithmic slope $g_N/\pi^2$ to within about $2\%$. Their phase-dependent part approaches the sum over channels as $\Delta/t\to0$ (SM, Sec.~S11).

\section{Conclusions and outlook}\label{sec:conclusion}
We have shown that the phase QFI of a superconducting junction is well defined once the phase is attached to the tunnel coupling. There the phase derivative of the Hamiltonian is the Josephson current. Attaching the phase to the order parameters instead adds the variance of the charge imbalance between the electrodes. In the physical gauge the QFI is a frequency moment of the microwave admittance. Band-limited absorption therefore gives a rigorous lower bound on the QFI and most of its phase dependence. For a single-channel contact we obtained the Andreev-pair contribution in closed form. We identified the charge-imbalance term that makes the simplest two-level Andreev Hamiltonian overestimate it. We also found that the continuum adds a phase-independent logarithm, while the phase dependence stays universal.

The general relations, Eqs.~(\ref{eq:vertex_gauge})--(\ref{eq:Fp}), the sum rules (\ref{eq:sumrules}), and the decompositions (\ref{eq:contrast})--(\ref{eq:counting}) hold for any junction Hamiltonian. Exact solutions of several extensions support the single-channel conclusions (SM, Secs.~S10--S12). In finite-length junctions up to twice the coherence length, the continuum still carries most of $F$, except near $\phi=\pi$ at high barrier transmission, where the Andreev pairs dominate. At a magnetic Yu--Shiba--Rusinov impurity and in an interacting quantum dot, $F$ jumps when the parity of the ground state changes, by factors between 0.16 and 2.1. In multichannel contacts with identical electrodes, mixed channels add exactly. In three-dimensional apices, the phase-dependent part follows the sum over channels as $\Delta/t\to0$, while the constant of the logarithmic term depends on the band. A self-consistent gap changes $F$ by less than $10\%$ for $\phi\leq0.65\pi$. Near $\phi=\pi$ the change reaches $44\%$ at intermediate coupling and a factor of four at strong coupling. Leads with different gaps, such as a Pb tip on Nb or on Al, change $F$ by $-2\%$ to $+57\%$. The gauge result needs the qualification of Eq.~(\ref{eq:alpha}) whenever the junction contains a normal region. The share $\alpha$ is then set by electrostatics. Interactions do not remove this dependence, even deep in the Coulomb-blockade regime.

These results establish a route to probing quantum phase information with atomic spatial resolution. The QFI of a superconducting STM junction can be bounded from below through its microwave admittance, while its spectral decomposition identifies the contributions of Andreev bound states and continuum quasiparticles. Established superconducting STM platforms, once phase biased through a low-impedance loop (Sec.~\ref{sec:loop}), provide natural opportunities to test these predictions. Aluminium tips and atomic point contacts offer natural benchmarks because their small superconducting gap places Andreev-pair transitions within the microwave frequency range, while their transmission channels can be characterized through current--voltage spectroscopy. Pb tips on Pb(111) or Nb provide complementary platforms. Their larger gaps keep the loop fluctuations slow compared with the Andreev transition, but they move the absorption to millimeter-wave and terahertz frequencies. Magnetic adatoms such as Mn and Fe on Pb(111), which host Yu--Shiba--Rusinov states~\cite{Heinrich2018}, offer a further opportunity to investigate the predicted changes in QFI across fermion-parity transitions.

The broader opportunity lies in unconventional and topological superconductivity, where superconducting phase and fermion parity govern the properties of low-energy quantum states. Magnetic atom chains on superconductors~\cite{NadjPerge2014} and vortex cores in Fe(Te,Se)~\cite{Wang2018} host candidate Majorana bound states whose phase-dependent excitations and fermion parity contribute to the QFI through Eqs.~(\ref{eq:qfi_pure}) and (\ref{eq:parity}). Sign-changing superconductors, including iron-based materials and cuprates~\cite{TsueiKirtley2000,Hanaguri2010}, provide further opportunities to investigate phase-sensitive quantum responses at the atomic scale. Extending the theory to these materials will require realistic band structures, multiorbital tunneling, topological electrodes, and junction charging effects. By linking the quantum geometry of superconducting states to measurable electrical responses, this work lays the foundation for atomic-scale spectroscopy of quantum phase information, with the potential to resolve how superconducting pairing, bound-state excitations, and topology shape the phase sensitivity of quantum materials.

\noindent\emph{Data availability.} The data that support the findings of this article are available from the authors upon reasonable request.

\bibliography{references}

\clearpage
\onecolumngrid
\begin{center}{\large\textbf{Supplemental Material}}\end{center}
\setcounter{section}{0}\setcounter{equation}{0}\setcounter{figure}{0}\setcounter{table}{0}
\renewcommand{\thesection}{S\arabic{section}}\renewcommand{\theequation}{S\arabic{equation}}
\renewcommand{\thefigure}{S\arabic{figure}}\renewcommand{\thetable}{S\arabic{table}}

\noindent Equation, figure, and section numbers without the prefix ``S'' refer to the main text.

\section{Notation and conventions}
We denote by $F$ the quantum Fisher information (QFI) of the family $\rho(\phi)$, by $O=\partial_\phi H_t$ the phase vertex in the coupling gauge, and by $O_{mn}=\bra{m}O\ket{n}$ and $E_{mn}=E_m-E_n$ its matrix elements and the excitation energies in the instantaneous eigenbasis. First-order perturbation theory gives $\langle m|\partial_\phi n\rangle=O_{mn}/(E_n-E_m)$ for $m\neq n$. The electron charge is $e>0$, and $\hat I=(ie/\hbar)[H_t,N_R]$ is the particle current into R multiplied by $e$. We use the Nambu spinor $\psi_i=(c_{i\uparrow},c_{i\downarrow}^\dagger)^T$ with Pauli matrices $\tau_{x,y,z}$. A singlet BCS Hamiltonian becomes $\sum_{ij}\psi_i^\dagger h_{ij}\psi_j+\text{const}$ with the BdG matrix
\begin{equation}
h=\begin{pmatrix}\hat h&\hat\Delta\\ \hat\Delta^\dagger&-\hat h^*\end{pmatrix}.
\end{equation}
In this basis the problem conserves the number of $\psi$ fermions, so the mean-field ground state is a Slater determinant of $\psi$ quasiparticles and the thermal state is $\propto e^{-\beta\sum_a\varepsilon_ad_a^\dagger d_a}$, where $d_a$ annihilates a quasiparticle in the BdG eigenstate $\ket{a}$. The electron numbers become $N_j=\sum_{i\in j}\psi_i^\dagger\tau_z\psi_i+\text{const}$. A pairing term $\Delta e^{i\chi}c^\dagger_\uparrow c^\dagger_\downarrow+{\rm H.c.}$ enters $h$ as $\Delta\tau_\chi$ with $\tau_\chi=\cos\chi\,\tau_x-\sin\chi\,\tau_y=e^{i\chi\tau_z/2}\tau_xe^{-i\chi\tau_z/2}$. The normal-state conductance is $G_N=g_N(2e^2/h)=g_Ne^2/\pi\hbar$ with $g_N=\sum_i\tau_i$, and $R_Q=h/4e^2$. In the chain model, energies are measured in units of the hopping $t$.

\section{Quantum Fisher information of mixed and BdG states}
\subsection{Mixtures of eigenstates}
Consider $\rho(\phi)=\sum_np_n(\phi)\ket{n(\phi)}\bra{n(\phi)}$ with nondegenerate levels, or with equal populations within degenerate subspaces. In the instantaneous eigenbasis,
\begin{equation}
(\partial_\phi\rho)_{mn}=\delta_{mn}\,\partial_\phi p_n+(p_n-p_m)\langle m|\partial_\phi n\rangle,
\label{eq:s_drho}
\end{equation}
where we used $\langle\partial_\phi m|n\rangle=-\langle m|\partial_\phi n\rangle$. The symmetric logarithmic derivative has matrix elements $L_{mn}=2(\partial_\phi\rho)_{mn}/(p_m+p_n)$ for $p_m+p_n>0$, so that
\begin{equation}
F=\Tr(\rho L^2)=\sum_{mn}\frac{p_m+p_n}{2}|L_{mn}|^2=\sum_{mn}\frac{2|(\partial_\phi\rho)_{mn}|^2}{p_m+p_n}
=\sum_n\frac{(\partial_\phi p_n)^2}{p_n}+2\sum_{m\neq n}\frac{(p_n-p_m)^2}{p_n+p_m}|\langle m|\partial_\phi n\rangle|^2.
\label{eq:s_diag}
\end{equation}
The first term is the population contribution $F_{\rm pop}$, and the second is the eigenstate contribution $F_{\rm eig}$. With $\langle m|\partial n\rangle=O_{mn}/(E_n-E_m)$ this is Eq.~(\ref{eq:contrast}). For a pure state ($p_0=1$), Eq.~(\ref{eq:s_diag}) reduces to Eq.~(\ref{eq:qfi_pure}). All families considered in this work have constant rank, so the discontinuities of the QFI at rank changes~\cite{Safranek2017} do not arise.

\subsection{BdG ground states}
Let $\ket{\Psi}$ be the Slater determinant built from the negative-energy BdG eigenstates $\ket{a}$, and $P=\sum_{\varepsilon_a<0}\ket{a}\bra{a}$. Its phase derivative is
\begin{equation}
\partial_\phi\ket{\Psi}=\sum_{\varepsilon_a<0<\varepsilon_b}\langle b|\partial_\phi a\rangle\,d_b^\dagger d_a\ket{\Psi}+i\alpha\ket{\Psi},
\end{equation}
where the real number $\alpha$ collects the rotations among occupied states, which change $\ket{\Psi}$ only by a phase. The particle--hole states $d_b^\dagger d_a\ket{\Psi}$ are orthonormal and orthogonal to $\ket{\Psi}$, so $F=4\sum_{a,b}|\langle b|\partial_\phi a\rangle|^2$, which with $\langle b|\partial_\phi a\rangle=\bra{b}o\ket{a}/(\varepsilon_a-\varepsilon_b)$ is the first form of Eq.~(\ref{eq:qfi_bdg}). Since $P^2=P$, the derivative $\partial_\phi P$ connects occupied and empty states only, $\partial_\phi P=P\,\partial_\phi P\,(1-P)+(1-P)\,\partial_\phi P\,P$, and $2\Tr(\partial_\phi P)^2=4\Tr[P\,\partial_\phi P(1-P)\partial_\phi P]=4\sum_{a,b}|\langle b|\partial_\phi a\rangle|^2$, which is the second form.

\subsection{Meaning of the QFI and of the precision bound}
\emph{Sudden phase step.} To second order in $d\phi$, $|\langle0(\phi)|0(\phi+d\phi)\rangle|^2=1-F^{(0)}d\phi^2/4$. If the flux changes suddenly, the state in the coupling gauge is still $\ket{0(\phi)}$ right after the step. The probability of finding the junction outside its new ground state is therefore $F^{(0)}d\phi^2/4$. In the pairing gauge the voltage pulse acts through the term $-\hbar\dot\phi Q$ of Eq.~(\ref{eq:Kp}) and rotates the state by $e^{id\phi Q}$. The probability is the same.

\emph{Measurements that depend on the phase.} The bound $1/\nu F$ holds for measurements whose operators do not depend on $\phi$. Suppose instead that the projectors of a measurement rotate with the phase, $\Pi_k(\phi)=U(\phi)\Pi_kU^\dagger(\phi)$. The outcome probabilities then equal those of the fixed projectors $\Pi_k$ in the family $U^\dagger(\phi)\ket{0(\phi)}$. They are limited by the QFI of that family, not by $F$. The current operator is of this type, because $O(\phi)=e^{-i\phi N_R/2}O(0)e^{i\phi N_R/2}$. A projective measurement of the current is therefore limited by the QFI of the family $e^{i\phi N_R/2}\ket{0(\phi)}$, in which the phase sits in the order parameter of electrode R.

The four-site junction of Fig.~\ref{fig:gauge}(b) shows the difference. For $t_J/t=0.8$, $0.4$, $0.2$, and $0.01$ the QFI is $0.087$, $0.025$, $0.0064$, and $2\times10^{-5}$. The Fisher information of a projective measurement of $O(\phi)$ is $0.023$, $0.033$, $0.044$, and $0.049$, and the QFI of the rotated family lies between $0.56$ and $0.60$. If the same projectors are held fixed at the reference phase, the Fisher information stays below $F^{(0)}$ at every $t_J$. The finite value for $t_J\to0$ reflects the relative phase of the two order parameters, which a current measurement compares directly. A detector that uses it would have to resolve the eigenvalues of a current operator that itself vanishes with $t_J$.

\subsection{BdG thermal states}
For $\rho=e^{-\beta\sum_a\varepsilon_ad_a^\dagger d_a}/Z$ with Fermi functions $f_a$, we apply Eq.~(\ref{eq:s_diag}) in the basis of quasiparticle occupations $\{n_a\}$, with probabilities $p(\{n\})=\prod_af_a^{n_a}(1-f_a)^{1-n_a}$. The single-particle vertex connects configurations that differ by moving one quasiparticle from state $a$ to state $b$, with $|\langle m|\partial n\rangle|=|o_{ba}|/|\varepsilon_b-\varepsilon_a|$. Summing $2(p_n-p_m)^2/(p_n+p_m)$ over the occupations of all other states gives $2(f_a-f_b)^2/[f_a(1-f_b)+f_b(1-f_a)]=2(f_a-f_b)\tanh[\beta(\varepsilon_b-\varepsilon_a)/2]$, where we used the identity $(f_a-f_b)/[f_a(1-f_b)+f_b(1-f_a)]=\tanh[\beta(\varepsilon_b-\varepsilon_a)/2]$. The occupations are independent binary variables with $\partial_\phi f_a=-\beta f_a(1-f_a)o_{aa}$, whose Fisher information is $\beta^2\sum_af_a(1-f_a)o_{aa}^2$. Together,
\begin{equation}
F_{\rm eig}=2\sum_{a\neq b}(f_a-f_b)\tanh\frac{\beta(\varepsilon_b-\varepsilon_a)}{2}\frac{|o_{ab}|^2}{(\varepsilon_a-\varepsilon_b)^2},\qquad F_{\rm pop}=\beta^2\sum_af_a(1-f_a)o_{aa}^2 ,
\label{eq:s_bdgthermal}
\end{equation}
which is Eq.~(\ref{eq:gausT}). For $\beta\to\infty$ it reduces to Eq.~(\ref{eq:qfi_bdg}). The symmetric logarithmic derivative of Gaussian fermionic states was derived in Ref.~\cite{Carollo2018}. Equation~(\ref{eq:s_bdgthermal}) separates its QFI into the eigenstate and population contributions used in the main text. We compared Eq.~(\ref{eq:s_bdgthermal}) with many-body calculations in Sec.~\ref{sec:s_numerics}.

\subsection{Parity sectors and mixtures}\label{sec:s_mix}
If $\rho=p_e\rho_e\oplus p_o\rho_o$ for all $\phi$, the symmetric logarithmic derivative is block diagonal, $L=L_e\oplus L_o$ with $L_s=\partial_\phi\ln p_s+\mathcal L_s$, where $\mathcal L_s$ is the symmetric logarithmic derivative of $\rho_s$ and $\Tr(\rho_s\mathcal L_s)=0$. Hence $F=\sum_sp_s[(\partial_\phi\ln p_s)^2+F[\rho_s]]$, and with $\sum_s(\partial p_s)^2/p_s=(\partial p_e)^2/(p_ep_o)$ this is Eq.~(\ref{eq:parity}). Finally, for $\phi$-independent weights $q_i$ the QFI is convex, $F[\sum_iq_i\rho_i(\phi)]\leq\sum_iq_iF[\rho_i(\phi)]$, because it is the largest classical Fisher information over all measurements and the classical Fisher information of a mixture cannot exceed the average over its components~\cite{Paris2009}.

\section{Admittance sum rules and bounds}
\subsection{Absorbed power}
For $\delta\phi(t)=a\cos\omega t$ the perturbation is $aO\cos\omega t$, and the golden rule gives the absorbed power $P=(a^2\omega/2)\chi''(\hbar\omega)$ with $\chi''(E)=\pi\sum_n|O_{n0}|^2\delta(E-E_{n0})$. The voltage amplitude is $V_\omega=\hbar\omega a/2e$, and comparison with $P=\frac12|V_\omega|^2\re Y$ gives Eq.~(\ref{eq:ReY}).

The geometric capacitance $C$ between tip and substrate is in parallel with the junction and adds $i\omega C$ to $Y(\omega)$. This term is purely imaginary. It therefore changes neither $\re Y$, nor the moments $m_k$, nor the sum rules, Eq.~(\ref{eq:sumrules}). It does contribute to $\im Y$, so it must be subtracted before the Josephson inductance $L_J$ is extracted from $\im Y$. The inductance $L_\infty$ belongs to frequencies above the electron bandwidth and cannot be obtained from microwave data. The capacitance can be determined independently, for example in the normal state or from the frequency dependence of $\im Y$ away from all resonances.

\subsection{Sum rules}
With $w_n=|O_{n0}|^2$, Eq.~(\ref{eq:ReY}) gives
\begin{equation}
m_k=\int_0^\infty d\omega\,\omega^k\re Y(\omega)=\Big(\frac{2e}{\hbar}\Big)^2\frac{\pi}{\hbar}\sum_nw_n\Big(\frac{E_{n0}}{\hbar}\Big)^{k-1}.
\label{eq:s_moments}
\end{equation}
For $k=-1$, $m_{-1}=(\pi e^2/\hbar)\,4\sum_nw_n/E_{n0}^2=(\pi e^2/\hbar)F^{(0)}$. For $k=0$, $m_0=(2e/\hbar)^2(\pi/2)\,2\sum_nw_n/E_{n0}$, and second-order perturbation theory, $\partial^2_\phi E_0=\langle\partial^2_\phi H_t\rangle-2\sum_nw_n/E_{n0}$, identifies $2\sum_nw_n/E_{n0}$ with $\chi_s$. For $k=1$, $m_1=(2e/\hbar)^2(\pi/\hbar)\Var(O)$, and $\langle\!\langle\hat I^2\rangle\!\rangle_0=(2e/\hbar)^2\Var(O)$. This establishes Eq.~(\ref{eq:sumrules}). The static inductance follows from $I(\phi)=(2e/\hbar)\partial_\phi E_0$, and the high-frequency inductance from the instantaneous (diamagnetic) response $\langle\partial^2_\phi H_t\rangle$, so that $m_0=(\pi/2)(L_\infty^{-1}-L_J^{-1})$ is the sum rule of an inductive element. It is the junction analog of the Ferrell--Glover--Tinkham sum rule, in which the absorption removed by the gap reappears in the inductive response of the condensate~\cite{FerrellGlover1958,TinkhamFerrell1959}.

\subsection{Bounds}
With $x_n=\sqrt{w_n}/E_{n0}$ and $y_n=\sqrt{w_n}$, the Cauchy--Schwarz inequality gives $\chi_s^2=4(\sum_nx_ny_n)^2\leq4\sum_nx_n^2\sum_ny_n^2=F^{(0)}\Var(O)$. Since $E_{n0}\geq\Delta_1$, $F^{(0)}=4\sum_nw_n/E_{n0}^2\leq(4/\Delta_1)\sum_nw_n/E_{n0}=2\chi_s/\Delta_1$ and $\chi_s\leq2\Var(O)/\Delta_1$. This is Eq.~(\ref{eq:bounds}). Rearranging the upper bound gives Eq.~(\ref{eq:gapbound}). The equalities hold if a single transition carries all the weight. For the band-limited bound, the unmeasured part $F^{(0)}-F_<=4\sum_{E_{n0}>E_c}w_n/E_{n0}^2$ is at most $(4/E_c)\sum_{E_{n0}>E_c}w_n/E_{n0}=2(\chi_s-\chi_s^<)/E_c$ and at most $(4/E_c^2)\sum_{E_{n0}>E_c}w_n=4[\Var(O)-\Var^<(O)]/E_c^2$, which is Eq.~(\ref{eq:window}).

The same steps hold when all sums are restricted to transitions below $E_c$. They give $F_<\geq(\chi_s^<)^2/\Var^<(O)$ and $\Delta_1\leq2\chi_s^</F_<$. These relations use band-limited data only. They remain useful when $\Delta/t$ is small, whereas the full moments $\chi_s$ and $\Var(O)$ grow with the bandwidth. For $\Delta/t=0.005$, $\tau=0.9$, and $\phi=0.8\pi$ the band-limited gap bound is $0.98\Delta$, $1.15\Delta$, and $1.61\Delta$ for $E_c=2.5\Delta$, $4\Delta$, and $8\Delta$. The actual gap is $\Delta_1=0.87\Delta$. The bound with the full moments is $69\Delta$. At the same point $\chi_s^2/\Var(O)=0.21$, $F^{(0)}=1.08$, and $2\chi_s/\Delta_1=86$.

\subsection{Finite temperature}
At finite temperature the net absorption is determined by $\chi''_T(E)=\pi\sum_{E_m>E_n}(p_n-p_m)|O_{mn}|^2\delta(E-E_{mn})$, and the same steps give $(\hbar/\pi e^2)m_{-1}=4\sum_{E_m>E_n}(p_n-p_m)|O_{mn}|^2/E_{mn}^2$, which is Eq.~(\ref{eq:Fabs}).

\section{Gauge transformation of the phase}
\subsection{Hamiltonian and vertex}
Since $e^{i\alpha N}ce^{-i\alpha N}=e^{-i\alpha}c$, the transformation $W=e^{i\phi Q}$ with $Q=(N_R-N_L)/4$ maps $c_L\to e^{i\phi/4}c_L$ and $c_R\to e^{-i\phi/4}c_R$. Hence $c_L^\dagger c_R\to e^{-i\phi/2}c_L^\dagger c_R$, which removes the phase from the tunneling term of Eq.~(\ref{eq:Ht}), while $c^\dagger_{j\uparrow}c^\dagger_{j\downarrow}\to e^{\pm i\phi/2}c^\dagger_{j\uparrow}c^\dagger_{j\downarrow}$ for $j=R,L$. The spectra of $H_t$ and $H_p=WH_tW^\dagger$ coincide, with $\ket{n_p}=W\ket{n_t}$. Differentiating $H_p$ with $\partial_\phi W=iQW$ gives Eq.~(\ref{eq:vertex_gauge}), and between eigenstates of $H_p$, $\bra{m_p}i[Q,H_p]\ket{n_p}=-i(E_m-E_n)Q_{mn}$ with $Q_{mn}=\bra{m_t}W^\dagger QW\ket{n_t}=\bra{m_t}Q\ket{n_t}$, which is Eq.~(\ref{eq:vertex_me}). The current operator follows from $[c^\dagger_Lc_R,N_R]=c_L^\dagger c_R$, which gives $\hat I=(ie/\hbar)[H_t,N_R]=(2e/\hbar)\partial_\phi H_t$.

\subsection{Relation between the QFIs}
In the pairing gauge the ground-state QFI is $4\sum_{n\neq0}|O_{n0}-iE_{n0}Q_{n0}|^2/E_{n0}^2$. Using $|O-iEQ|^2=|O|^2+E^2|Q|^2+2E\,\im(O^*Q)$ and $\sum_{n\neq0}|Q_{n0}|^2=\Var(Q)$ gives Eq.~(\ref{eq:Fp}).

\subsection{Time-dependent flux}
If $i\hbar\partial_t\ket{\psi_t}=H_t(\phi(t))\ket{\psi_t}$, then $\ket{\psi_p}=W\ket{\psi_t}$ obeys $i\hbar\partial_t\ket{\psi_p}=(H_p+i\hbar\dot WW^\dagger)\ket{\psi_p}=(H_p-\hbar\dot\phi Q)\ket{\psi_p}$, which is Eq.~(\ref{eq:Kp}). For $\delta\phi=a\cos\omega t$ the perturbation in the pairing frame is $a\cos(\omega t)\,\partial_\phi H_p+\hbar a\omega\sin(\omega t)\,Q$. Its absorptive component, proportional to $e^{-i\omega t}$, has matrix element $\frac a2[(\partial_\phi H_p)_{m0}+i\hbar\omega Q_{m0}]$, which at resonance, $\hbar\omega=E_{m0}$, equals $\frac a2O_{m0}$ by Eq.~(\ref{eq:vertex_me}). Absorption rates are therefore identical in both descriptions.

In the theory of superconducting circuits, the description in which $\dot\phi$ does not appear explicitly is called the irrotational gauge~\cite{You2019,Riwar2022}. For a loop with two junctions of capacitances $C_L$ and $C_R$ it assigns the share $C_R/(C_L+C_R)$ of the flux to the left junction. This is the share $\alpha_C$ of Sec.~\ref{sec:s_finite}. For a point contact the whole flux is assigned to the contact, which is the coupling gauge.

\subsection{Decoupled electrodes}
Consider the parametrizations $H_\Lambda(\phi)=e^{i\phi\Lambda}H_te^{-i\phi\Lambda}$ with $\Lambda=\lambda_LN_L+\lambda_RN_R$. At $t_{ij}=0$, $H_t$ does not depend on $\phi$, so the ground state is $e^{i\phi\Lambda}\ket{0}$ and $F_\Lambda=4\Var_0(\Lambda)$. The decoupled BCS ground state is a product over the electrodes, so $\Var_0(\Lambda)=\lambda_L^2\Var N_L+\lambda_R^2\Var N_R$, which vanishes only for $\lambda_L=\lambda_R=0$. Moreover, $\partial_\phi H_\Lambda$ differs from $(\hbar/2e)\hat I$ by $i[\Lambda,H_\Lambda]$, so only $\Lambda=0$ has the current operator as its vertex.

For the pairing gauge, $4\Var(Q)=\frac14(\Var N_L+\Var N_R)$. In a BCS state each pair of time-reversed states $k$ contributes $4u_k^2v_k^2=\Delta^2/E_k^2$ to $\Var N$. With the normal density of states $\nu_j$ per spin and volume, $\sum_k\Delta^2/E_k^2\simeq\nu_jV_j\int d\xi\,\Delta^2/(\xi^2+\Delta^2)=\pi\nu_jV_j\Delta$, which gives Eq.~(\ref{eq:artefact}). For an open half-filled chain of $N_L$ sites the single-particle energies are $\varepsilon_n=-2t\cos[\pi n/(N_L+1)]$, so that for two identical chains $4\Var(Q)=\frac12\sum_n\Delta^2/(\varepsilon_n^2+\Delta^2)\simeq N_L\Delta/4t$.

\subsection{Multichannel contacts}
In the wide-band limit the scattering matrix of a short contact decomposes into eigenchannels, and the BdG problem separates into independent single-channel problems~\cite{Beenakker1991}. The ground state is then a product $\otimes_i\ket{0_i(\phi)}$ and $O=\sum_iO_i$. Since the QFI of a product of states is the sum of the individual QFIs, and $\chi_s$ and $\Var(O)$ are likewise additive, all results of Secs.~\ref{sec:sumrules} and \ref{sec:contact} apply channel by channel.

\section{Andreev bound states of the single-channel contact}
\subsection{Surface and contact Green's functions}
For a semi-infinite half-filled chain with real gap, the BdG Hamiltonian $\hat h\tau_z+\Delta\tau_x$ has the resolvent $G(E)=(E+\hat h\tau_z+\Delta\tau_x)\,\mathcal R(E)$ with $\mathcal R(E)=(E^2-\hat h^2-\Delta^2)^{-1}$. Odd powers of $\hat h$ have no diagonal elements on a bipartite lattice, so the surface element is
\begin{equation}
g(E)=f(E)\,(E+\Delta\tau_x),\qquad f(E)=\frac{g_N(\Omega)}{\Omega},\quad\Omega^2=E^2-\Delta^2,
\end{equation}
where $g_N$ is the normal-state surface Green's function. Inside the gap, $\Omega=i\kappa$ with $\kappa=\sqrt{\Delta^2-E^2}$ and $f=-p(\kappa)/\kappa$, where $p(\kappa)=[\sqrt{\kappa^2+4t^2}-\kappa]/2t^2$. Inside the band ($0<\Omega^2<4t^2$) the retarded function is $f=[1-i\,{\rm sgn}(E)\sqrt{4t^2/\Omega^2-1}]/2t^2$. In the wide-band limit $p\to\pi\nu$, with $\nu$ the normal density of states at the chain end. The bond is $T=-t_J\tau_ze^{i\phi\tau_z/2}$, and the contact Green's function is $G_c=M^{-1}$ with $M=\begin{pmatrix}g^{-1}&-T\\-T^\dagger&g^{-1}\end{pmatrix}$. The single-particle vertex acts only on the contact sites, $o=\begin{pmatrix}0&\partial_\phi T\\ \partial_\phi T^\dagger&0\end{pmatrix}$, so Eq.~(\ref{eq:qfi_bdg}) can be written as Eq.~(\ref{eq:Fgf}) with the contact spectral function $A(E)=\sum_a\delta(E-\varepsilon_a)\Pi_C\ket{a}\bra{a}\Pi_C$, where $\Pi_C$ projects onto the two contact sites.

\subsection{Bound-state energy}
Bound states satisfy $\det(1-gTgT^\dagger)=0$. Using $T(E+\Delta\tau_x)T^\dagger=t_J^2(E-\Delta\tau_\phi)$ with $\tau_\phi=e^{i\phi\tau_z/2}\tau_xe^{-i\phi\tau_z/2}$, one finds, with $\gamma=t_Jp(\kappa)$,
\begin{equation}
\det(1-gTgT^\dagger)=(1+\gamma^2)^2-\frac{4\gamma^2\Delta^2\sin^2(\phi/2)}{\kappa^2}.
\end{equation}
Its zero gives $\kappa_A^2=(1-\rho^2)\Delta^2\sin^2(\phi/2)$ with $\rho=(1-\gamma^2)/(1+\gamma^2)$, which is Eq.~(\ref{eq:lattEA}). In the wide-band limit $\rho=\sqrt{1-\tau}$ with $\tau=4\gamma^2/(1+\gamma^2)^2$ [Eq.~(\ref{eq:tau}) at $p=1/t$], and $E_A=\Delta\sqrt{1-\tau\sin^2(\phi/2)}$. The residue of $G_c$ at $\pm E_A$ is $R_\pm=vv^\dagger/(v^\dagger\partial_EMv)$, where $v$ is the null vector of $M(\pm E_A)$.

\subsection{Matrix elements in the wide-band limit}\label{sec:s_wb}
We work in the pairing gauge (gaps $\Delta e^{\mp i\phi/2}$, bond $T=-t_J\tau_z$), where $g_L^{-1}(E)=(E-\Delta\tau_L)/\pi\nu\kappa$ with $\tau_L=c\,\tau_x+d\,\tau_y$, $c=\cos(\phi/2)$, $d=\sin(\phi/2)$, and $r=\sqrt{1-\tau}$. We define $\eta=\Delta(c+ird)/E_A$, which has $|\eta|=1$, and the spinors $u=(1,\eta)^T/\sqrt2$ and $v=(1,-\eta)^T/\sqrt2$. The normalized contact amplitudes of the bound states at $\pm E_A$ are
\begin{equation}
\psi_{L+}=\sqrt w\,u,\quad\psi_{L-}=\sqrt w\,v,\quad \psi_{R\pm}=-\gamma^{-1}\tau_z\mathcal A(\pm E_A)\psi_{L\pm},\quad \mathcal A(E)=(E-\Delta\tau_L)/\kappa .
\end{equation}
The spinor products $u^\dagger\tau_zv=1$, $u^\dagger\tau_xv=-ird\Delta/E_A$, $u^\dagger\tau_yv=ic\Delta/E_A$, and $u^\dagger\tau_Lu=\Delta(c^2+rd^2)/E_A$, together with the normalization $\sum_j\psi_j^\dagger(\partial_Eg_j^{-1})\psi_j=1$ and $\partial_Eg^{-1}=\Delta(\Delta-E\tau)/\pi\nu\kappa^3$, determine the weight of the bound state on the contact sites,
\begin{equation}
w=\frac{\pi\nu\kappa^3}{2\Delta^2d^2(1-r)}=\frac{\pi\nu\kappa_A}{1+\gamma^2}.
\end{equation}

\emph{Current matrix element.} In the pairing gauge, $WoW^\dagger$ has contact blocks $\mp it_J/2$, so $O_{eg}=-\frac{it_J}{2}\psi_{L+}^\dagger\psi_{R-}+\frac{it_J}{2}\psi_{R+}^\dagger\psi_{L-}$. A direct calculation gives $\psi_{L+}^\dagger\psi_{R-}=-\psi_{R+}^\dagger\psi_{L-}=-w\Delta^2d^2r(1-r)/(\gamma\kappa E_A)$, and hence
\begin{equation}
O_{eg}=\frac{it_Jw}{\gamma\kappa}\frac{\Delta^2d^2r(1-r)}{E_A}=i\,r\,\frac{\Delta^2d^2(1-r^2)}{2E_A}=i\sqrt{1-\tau}\,\frac{\Delta^2-E_A^2}{2E_A},
\end{equation}
where we used $t_Jw/\gamma\kappa=1/(1+\gamma^2)$, $2/(1+\gamma^2)=1+r$, and $\Delta^2-E_A^2=\Delta^2d^2(1-r^2)$. This is Eq.~(\ref{eq:pairel_t}).

\emph{Charge imbalance.} $Q_{eg}=\frac14(S_R-S_L)$ with $S_j=\sum_{x\in j}\psi_+(x)^\dagger\tau_z\psi_-(x)$. Inside electrode $j$ the bound state is generated by the contact, $\psi_\pm(x)=[G_j(\pm E_A)]_{x1}u_{j\pm}$ with $u_{R\pm}=T^\dagger\psi_{L\pm}$ and $u_{L\pm}=T\psi_{R\pm}$. Therefore $S_j=u_{j+}^\dagger M_ju_{j-}$ with $M_j=[G_j(E_A)\tau_zG_j(-E_A)]_{11}=e^{i\chi_j\tau_z/2}M_0e^{-i\chi_j\tau_z/2}$, where $\chi_j$ is the gap phase of electrode $j$. Expanding $G=(E+\hat h\tau_z+\Delta\tau_x)\mathcal R$ and using $\mathcal R(\pm E_A)=-\mathcal R_\kappa$ with $\mathcal R_\kappa=(\kappa^2+\hat h^2)^{-1}$,
\begin{equation}
M_0=[\mathcal R_\kappa^2]_{11}\big[-(E_A^2+\Delta^2)\tau_z+2iE_A\Delta\tau_y\big]+[\hat h^2\mathcal R_\kappa^2]_{11}\tau_z=\frac{\pi\nu E_A}{\kappa^3}\big(-E_A\tau_z+i\Delta\tau_y\big).
\end{equation}
Here we used the wide-band lattice sums $[\mathcal R_\kappa]_{11}=\pi\nu/\kappa$, $[\mathcal R^2_\kappa]_{11}=-\partial_{\kappa^2}[\mathcal R_\kappa]_{11}=\pi\nu/2\kappa^3$, and $[\hat h^2\mathcal R^2_\kappa]_{11}=[\mathcal R_\kappa]_{11}-\kappa^2[\mathcal R_\kappa^2]_{11}=\pi\nu/2\kappa$. On the lattice, $[\mathcal R_\kappa]_{11}=p(\kappa)/\kappa$. Evaluating the spinor products in the rotated Pauli basis $(\tau_L,\tau_\perp,\tau_z)$ with $\tau_\perp=c\tau_y-d\tau_x$ yields
\begin{equation}
S_R=-\frac{t_J^2w\pi\nu}{\kappa^3}\Delta^2d^2r(1+r),\qquad S_L=+\frac{t_J^2w\pi\nu}{\gamma^2\kappa^3}\Delta^2d^2r(1-r).
\end{equation}
With $(1-r)/\gamma^2=1+r$, $t_J^2w\pi\nu=\gamma^2\kappa(1+r)/2$, and $\kappa^2=\Delta^2d^2(1-r^2)$,
\begin{equation}
Q_{eg}=-\frac{\gamma^2(1+r)^2\Delta^2d^2r}{4\kappa^2}=-\frac{\gamma^2(1+r)r}{4(1-r)}=-\frac r4,
\end{equation}
which is Eq.~(\ref{eq:pairel_q}).

\emph{Pairing-gauge matrix element.} By Eq.~(\ref{eq:vertex_me}),
\begin{equation}
(\partial_\phi H_p)_{eg}=O_{eg}-2iE_AQ_{eg}=i\,r\Big[\frac{\Delta^2-E_A^2}{2E_A}+\frac{E_A}{2}\Big]=i\sqrt{1-\tau}\,\frac{\Delta^2}{2E_A},
\end{equation}
which is Eq.~(\ref{eq:pairel_p}) and coincides with the matrix element of $\partial_\phi H_A$ for $H_A=\Delta[c\sigma_z+rd\sigma_x]$. The pair contribution to the QFI is $4|O_{eg}|^2/(2E_A)^2$, which gives Eq.~(\ref{eq:Fpair}).

\subsection{Relation to earlier results for the Andreev levels}
\emph{Two-level Hamiltonian with a phase factor.} Zazunov \emph{et al.}~\cite{Zazunov2003,Zazunov2005} derived the two-level Hamiltonian
\begin{equation}
H_Z(\phi)=-\Delta\begin{pmatrix}0&z\,e^{-ir\phi/2}\\ z^*e^{ir\phi/2}&0\end{pmatrix},\qquad z=c+ird,
\end{equation}
with $c$, $d$, and $r$ as defined above. Without the factors $e^{\mp ir\phi/2}$ it equals $H_A$ up to a constant rotation. We write $z=(E_A/\Delta)e^{i\beta}$ with $\tan\beta=r\tan(\phi/2)$, so that the off-diagonal element has the phase $\beta-r\phi/2$. The matrix element of $\partial_\phi H_Z$ between the two eigenstates is $E_A|\partial_\phi(\beta-r\phi/2)|$. With $\partial_\phi\beta=(r/2)\Delta^2/E_A^2$ this gives
\begin{equation}
|\bra{e}\partial_\phi H_Z\ket{g}|=\frac r2\Big(\frac{\Delta^2}{E_A}-E_A\Big)=\sqrt{1-\tau}\,\frac{\Delta^2-E_A^2}{2E_A},
\end{equation}
which is Eq.~(\ref{eq:pairel_t}). Without the phase factors the second term is absent, and the result is Eq.~(\ref{eq:pairel_p}). The phase factor thus subtracts $rE_A/2=2E_A|Q_{eg}|$, the charge-imbalance term of Eq.~(\ref{eq:coherent}). In Refs.~\cite{Zazunov2003,Zazunov2005} it follows from the charge neutrality of the electrodes. The QFI of $H_Z$ is exactly $F_{\rm pair}$.

\emph{Strength of the absorption line.} In the wide-band limit the Andreev-pair line of a short contact is~\cite{Kos2013}
\begin{equation}
\re Y(\omega)=G_N\,\frac{\pi^2(\Delta^2-E_A^2)[E_A^2-\Delta^2\cos^2(\phi/2)]}{2E_A^3}\,\delta(\hbar\omega-2E_A).
\end{equation}
Its $\omega^{-1}$ moment, inserted into Eq.~(\ref{eq:sumrules}), gives $\tau(\Delta^2-E_A^2)[E_A^2-\Delta^2\cos^2(\phi/2)]/4E_A^4$. With $E_A^2-\Delta^2\cos^2(\phi/2)=(1-\tau)\Delta^2\sin^2(\phi/2)$ this is Eq.~(\ref{eq:Fpair}).

\emph{Large-gap limit.} The charge-imbalance term is small when the bound state has little weight in the electrodes. A quantum dot with couplings $\Gamma_L=\Gamma_R=\Gamma/2$ illustrates this. Here $\Gamma_j=t_j^2/t$ is the half-width due to electrode $j$, and the level energy is $0.7\Gamma$. At $\phi=0.6\pi$ the squared matrix element in the pairing gauge exceeds that in the coupling gauge with $\alpha=1/2$ by $16\%$, $1.4\%$, and $0.1\%$ for $\Gamma/\Delta=0.4$, $0.1$, and $0.025$. The excess is $2.1$--$2.3$ times $E_A^2/\Delta^2$.

\subsection{Inversion symmetry}
Let $P$ exchange $c_{L,x,\sigma}\leftrightarrow c_{R,x,\sigma}$, with sites labeled by their distance from the contact, and let $K$ denote complex conjugation in the Fock basis of real orbitals. For identical electrodes with real gaps, $PH_t(\phi)P^{-1}=H_t(-\phi)$ and $KH_t(-\phi)K=H_t(\phi)$, so the antiunitary operator $\mathcal A=PK$ commutes with $H_t(\phi)$ for all $\phi$ and $\mathcal A^2=1$. Nondegenerate eigenstates can then be chosen invariant under $\mathcal A$. For an operator with $\mathcal AX\mathcal A^{-1}=\epsilon X$, $X_{mn}=\langle\mathcal Am|\mathcal AXn\rangle^*=\epsilon X_{mn}^*$. Differentiating $\mathcal AH_t(\phi)\mathcal A^{-1}=H_t(\phi)$ gives $\epsilon=+1$ for $O$, while $PQP^{-1}=-Q$ and $KQK=Q$ give $\epsilon=-1$ for $Q$. Hence $O_{eg}$ and $-2iE_AQ_{eg}$ are both real, and $|O_{eg}-2iE_AQ_{eg}|=||O_{eg}|\pm2E_A|Q_{eg}||$. The explicit wide-band amplitudes of Sec.~\ref{sec:s_wb} select the upper sign, which is Eq.~(\ref{eq:coherent}). In that basis $O_{eg}$ is imaginary and $Q_{eg}$ is real. Only the relative phase matters.

\subsection{Finite bandwidth}
On the lattice, $g^{-1}=(E-\Delta\tau)\,\mathfrak h(E)$ with $\mathfrak h=1/p(\kappa)\kappa$, and $\partial_Eg^{-1}=\mathfrak h+(E-\Delta\tau)\partial_E\mathfrak h$ with $\partial_E\mathfrak h=(p'\kappa+p)E/(p\kappa)^2\kappa$. Using $u^\dagger(E_A-\Delta\tau_L)u=-\Delta^2d^2\rho(1-\rho)/E_A$,
\begin{equation}
u^\dagger\partial_Eg^{-1}u=\frac{\Delta^2d^2(1-\rho)}{p\kappa^3}\Big[1-\frac{\kappa\rho p'}{p}\Big],
\end{equation}
so the contact weight equals its wide-band expression (with $\pi\nu\to p(\kappa_A)$) divided by $1-\kappa\rho p'/p$. The contact algebra for $O_{eg}$ is otherwise unchanged, so $|O_{eg}|=Z_A\rho(\Delta^2-E_A^2)/2E_A$ with $Z_A^{-1}=1-\kappa_A\rho p'/p$. Since $\rho'=-4\gamma\gamma'/(1+\gamma^2)^2=-(1-\rho^2)p'/p$ and $\kappa_A^2=\Delta^2d^2(1-\rho^2)$, this equals $1+\Delta^2d^2\rho\rho'/\kappa_A$, which is Eq.~(\ref{eq:lattvertex}).

\subsection{Evaluation of the spectral representation}\label{sec:s_quad}
The continuum part of $A(E)$ is evaluated on the energies $E=\Delta\cosh v$ ($\Omega=\Delta\sinh v$) with $v=v_{\max}(1-w^2)$ and $v_{\max}={\rm arcsinh}(2t/\Delta)$, using Gauss--Legendre points $w\in(0,1)$ and the measure $dE=\Omega\,dv$. This substitution removes the $1/\Omega$ singularity at the gap edge and the square-root singularity at the band edge, and samples the continuum uniformly in $\ln E$. The bound-state residues are obtained from the null vector of $M(\pm E_A)$ with the exact $E_A$ of Eq.~(\ref{eq:lattEA}). Equation~(\ref{eq:Fgf}) then becomes a double sum. The Andreev-pair, Andreev--continuum, and continuum--continuum contributions follow by restricting the sum. Replacing $(E'-E)^{-2}$ by $(E'-E)^{-1}$ or $1$ gives $\chi_s$ and $\Var(O)$. With $300$ points the spectral sum rule holds to $2.4\times10^{-14}$ and the QFI is converged to $10^{-14}$.

\section{Tunnel limit and ultraviolet behavior}
\subsection{Second order in the tunnel coupling}
To order $t_J^2$, Eq.~(\ref{eq:Fgf}) is evaluated with uncoupled surfaces, $A_j(E)=[\rho_N(\Omega)/|\Omega|](|E|+{\rm sgn}(E)\Delta\tau_x)$ with $\rho_N=\sqrt{4t^2-\Omega^2}/2\pi t^2$. Using $\partial_\phi T=-(it_J/2)e^{i\phi\tau_z/2}$ and $e^{i\phi\tau_z/2}\tau_xe^{-i\phi\tau_z/2}=\cos\phi\,\tau_x-\sin\phi\,\tau_y$, the trace equals $t_J^2\rho_N\rho_N'(|E||E'|-\Delta^2\cos\phi)/|\Omega\Omega'|$ for $E<0<E'$. With $dE/|\Omega|=d\Omega/|E|$,
\begin{equation}
F^{(2)}=4t_J^2\int_0^{2t}\!\!\int_0^{2t}d\Omega\,d\Omega'\,\frac{\rho_N\rho_N'}{(E+E')^2}\Big[1-\frac{\Delta^2\cos\phi}{EE'}\Big]\equiv t_J^2(A_0-A_1\cos\phi).
\label{eq:s_second}
\end{equation}
For $\Delta\ll t$, $\rho_N\to1/\pi t$, and with $\Omega=\Delta\sinh u$ one finds $A_1\to(4/\pi^2t^2)J$, where $J=\int\!\!\int du\,dv\,(\cosh u+\cosh v)^{-2}$. Writing $(E+E')^{-2}=\int_0^\infty ds\,s\,e^{-s(E+E')}$ and using $\int_0^\infty du\,e^{-s\cosh u}=K_0(s)$ gives $J=\int_0^\infty s\,K_0(s)^2ds=\lim_{\mu\to0}\pi\mu/(2\sin\pi\mu)=\frac12$. With $\tau\simeq4t_J^2/t^2$ this yields Eq.~(\ref{eq:tunnel}). Similarly, $A_0t_J^2=(\tau/\pi^2)\ln(t/\Delta)+O(\tau)$, which is the logarithmic term at leading order in $\tau$. The Ambegaokar--Baratoff relation $I_cR_N=\pi\Delta/2e$ gives $E_J=\hbar I_c/2e=g_N\Delta/4$.

\subsection{Logarithmic term}
By Eq.~(\ref{eq:sumrules}), $F^{(0)}=(\hbar/\pi e^2)\int_0^\infty\re Y\,d\omega/\omega$. We choose $\omega_*$ with $\Delta\ll\hbar\omega_*\ll\Lambda$ and split the integral. Above $\omega_*$, $\re Y=G_N[u(\hbar\omega/\Lambda)+o(1)]$ with a profile $u$ that depends neither on $\phi$ nor on $\Delta$, which gives $(g_N/\pi^2)\ln(\Lambda/\hbar\omega_*)+c_u+o(1)$. Below $\omega_*$, $\re Y$ is a function of $\hbar\omega/\Delta$, $\tau$, and $\phi$, so the integral equals $(g_N/\pi^2)\ln(\hbar\omega_*/\Delta)+f_\tau(\phi)+o(1)$, where
\begin{equation}
f_\tau(\phi)=\lim_{X\to\infty}\Big[\frac{\hbar}{\pi e^2}\int_0^{X\Delta/\hbar}\re Y\,\frac{d\omega}{\omega}-\frac{g_N}{\pi^2}\ln X\Big]
\end{equation}
exists because the corrections to $\re Y=G_N$ are integrable against $d\omega/\omega$. The dependence on $\omega_*$ cancels, which gives Eq.~(\ref{eq:uv}) with $C_{\rm UV}=c_u$. The exact solution supports these assumptions. First, $\re Y/G_N\to1$ for $\Delta\ll\hbar\omega\ll t$ [Fig.~\ref{fig:spectrum}(a)]. Second, $\partial F/\partial\ln(t/\Delta)\to\tau/\pi^2$, with ratios $1.0007$, $1.0064$, and $1.0049$ for $\tau=0.05$, $0.5$, and $0.9$ at $\Delta/t\approx0.003$. Third, $F(\phi)-F(0)$ converges as $\Delta/t\to0$.

\begin{figure}[t]
\includegraphics[width=\textwidth]{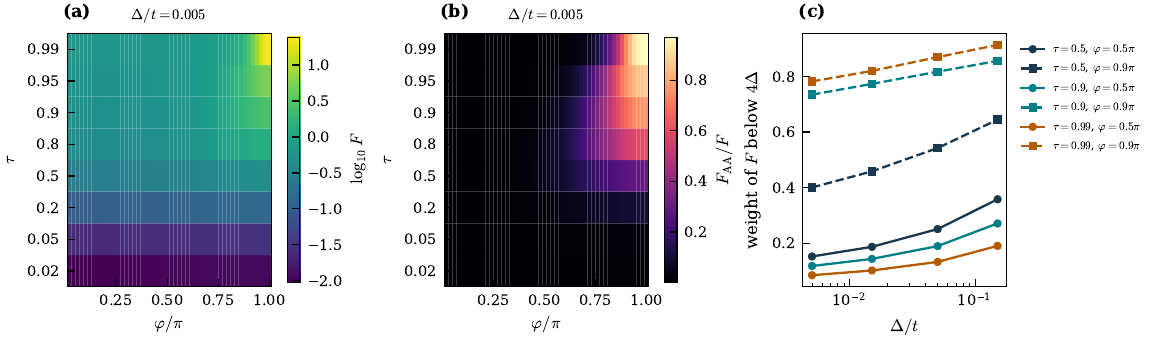}
\caption{\textbf{QFI maps of the chain model.} Exact solution. (a) $\log_{10}F$ and (b) Andreev-pair share $F_{\rm AA}/F$ versus $\phi$ and $\tau$ at $\Delta/t=0.005$. (c) Weight of $F$ below $4\Delta$ versus $\Delta/t$ for $\tau=0.5$, 0.9, and 0.99 at $\phi=0.5\pi$ (solid) and $0.9\pi$ (dashed).}
\label{fig:s_d1map}
\end{figure}

\emph{Maps of the exact solution.} Figure~\ref{fig:s_d1map} shows the exact solution at $\Delta/t=0.005$ from 1600 parameter points (Sec.~\ref{sec:s_numerics}). The Andreev-pair share $F_{\rm AA}/F$ spans 0 to 0.97 and is large only near $\phi=\pi$ at high $\tau$. The weight of $F$ below $4\Delta$ decreases steadily as $\Delta/t$ decreases. At $\tau=0.9$ and $\phi=\pi/2$ it is 0.271, 0.189, 0.143, and 0.118 at $\Delta/t=0.15$, 0.05, 0.015, and 0.005, as expected from the logarithmic term. At $\Delta/t=0.005$ the wide-band pair formula, Eq.~(\ref{eq:Fpair}), agrees with the exact pair term to 1\%, 2\%, and 5\% for $\tau=0.5$, 0.9, and 0.99 and $\phi\geq\pi/2$. In the same range the two-level value exceeds the exact pair term by factors of 4.0--16, 1.3--4.9, and 1.0--4.0.

\subsection{Wide-band limit and convergence with frequency}
In the limit $\Delta/t\to0$ the function $f_\tau(\phi)$ follows from the published admittance of a short contact~\cite{Kos2013},
\begin{equation}
f_\tau(\phi)-f_\tau(0)=F_{\rm pair}(\phi)+\frac{\tau}{\pi^2}\int_0^\infty\frac{d\omega}{\omega}\,\frac{\re Y_{\rm cont}(\omega,\phi)-\re Y_{\rm cont}(\omega,0)}{G_N},
\end{equation}
where $Y_{\rm cont}$ contains the transitions from the Andreev level to the continuum and across the continuum. We evaluated the integral with the expressions of Ref.~\cite{Kos2013}. At $\phi=\pi$ it gives $[f_\tau(\pi)-f_\tau(0)]/\tau=0.1159$, $0.3684$, $2.396$, and $24.92$ for $\tau=0.05$, $0.5$, $0.9$, and $0.99$. The chain model gives $0.1156$, $0.3651$, $2.369$, and $24.18$ at $\Delta/t=0.003$ and $0.1158$, $0.3672$, $2.387$, and $24.66$ at $\Delta/t=0.001$. The two calculations thus agree, with corrections linear in $\Delta/t$.

The modulation converges quickly with the upper frequency limit. In the tunnel limit the share below $\hbar\omega_c=X\Delta$ is $2\int\!\!\int du\,dv\,(\cosh u+\cosh v)^{-2}$ over the region $\cosh u+\cosh v<X$. It equals $0.30$, $0.67$, $0.90$, and $0.97$ for $X=2.5$, 4, 8, and 16. At higher transmission the Andreev levels move the weight to lower frequencies, and the shares are larger (Table~\ref{tab:s_mod}).

\begin{table}[h]
\caption{\textbf{Convergence of the phase dependence.} Phase dependence $\delta F=F^{(0)}(\phi)-F^{(0)}(0)$ of the chain model at $\Delta/t=0.005$ and the fraction carried by transitions below $\hbar\omega_c$.}
\label{tab:s_mod}
\begin{ruledtabular}
\begin{tabular}{ccccccc}
$\tau$ & $\phi/\pi$ & $\delta F$ & $2.5\Delta$ & $4\Delta$ & $8\Delta$ & $16\Delta$\\
\hline
0.05 & 0.5 & 0.0027 & 0.35 & 0.70 & 0.91 & 0.97\\
0.5 & 0.55 & 0.0473 & 0.65 & 0.84 & 0.96 & 0.99\\
0.5 & 0.9 & 0.1678 & 0.81 & 0.92 & 0.98 & 1.00\\
0.9 & 0.55 & 0.0695 & 0.68 & 0.86 & 0.96 & 0.99\\
0.9 & 0.8 & 0.5693 & 0.93 & 0.97 & 0.99 & 1.00\\
0.9 & 0.9 & 1.394 & 0.97 & 0.99 & 1.00 & 1.00\\
0.99 & 0.9 & 2.158 & 0.98 & 0.99 & 1.00 & 1.00\\
\end{tabular}
\end{ruledtabular}
\end{table}

\subsection{Normal-state limit}
For $\Delta=0$, $H_t(\phi)=UH_t(0)U^\dagger$ with $U=e^{-i\phi N_R/2}$, so $F=4\Var(N_R/2)=\Var(N_R)$. This holds for any normal junction. The transformation $U$ also shows that no equilibrium property of the normal junction depends on $\phi$. The QFI then measures only the charge that a sudden phase step moves across the contact. The ground-state charge fluctuations grow logarithmically with system size~\cite{KlichLevitov2009}. The superconducting gap cuts this growth off at the coherence length, i.e., at energies of order $\Delta$.

\section{Finite temperature and parity}
Equation~(\ref{eq:s_diag}) with $|\langle m|\partial n\rangle|=|O_{mn}|/|E_{mn}|$ gives Eq.~(\ref{eq:contrast}). Term by term, $(p_n-p_m)^2/(p_n+p_m)=c_{mn}|p_n-p_m|\leq|p_n-p_m|$ with the contrast $c_{mn}=|p_n-p_m|/(p_n+p_m)\in[0,1]$, so $F_{\rm eig}\leq F_{\rm abs}$ whenever lower levels are more populated, with equality only if every $c_{mn}$ is $0$ or $1$. For Gibbs states $c_{mn}=\tanh(\beta E_{mn}/2)$ and $\partial_\phi p_n=-\beta p_n(O_{nn}-\langle O\rangle)$, so $F_{\rm pop}=\beta^2\Var_p(O_{nn})$.

\emph{Andreev-level model.} We retain the even states $\ket{g}$ (energy $-E_A$) and $\ket{e}$ ($+E_A$) and the odd doublet at zero energy, whose energy does not depend on $\phi$. Energies are measured relative to the continuum. The populations are either thermal, or thermal within the even sector with a fixed odd-parity probability $p_o$ (poisoning). The pair matrix element is the physical one, Eq.~(\ref{eq:pairel_t}). Then $F_{\rm abs}=(p_g-p_e)F_{\rm pair}$, $F_{\rm eig}=(p_g-p_e)^2F_{\rm pair}/(p_g+p_e)$, and $F_{\rm pop}=\sum_s(\partial_\phi p_s)^2/p_s$ includes the parity contribution of Eq.~(\ref{eq:parity}). Table~\ref{tab:thermal} lists the results shown in Fig.~\ref{fig:thermal}. Table~\ref{tab:gthermal} gives the thermal BdG state of the full chain, which includes the continuum, from Eq.~(\ref{eq:s_bdgthermal}).

\begin{table}[h]
\caption{\textbf{Thermal QFI of the Andreev levels.} Andreev-level model at $\tau=0.9$ and $\phi=0.9\pi$ with the physical matrix element. The ground-state pair QFI is $1.294$, and the two-level Hamiltonian gives $1.679$.}
\label{tab:thermal}
\begin{ruledtabular}
\begin{tabular}{cccccc}
$k_BT/\Delta$ & parity & $F_{\rm abs}$ & $F_{\rm eig}$ & $F_{\rm pop}$ & $F$\\
\hline
0.033 & thermal ($p_o=0.000$) & 1.294 & 1.294 & 0.002 & 1.296\\
0.033 & poisoned ($p_o=0.2$) & 1.035 & 1.035 & 0.000 & 1.035\\
0.133 & thermal ($p_o=0.127$) & 1.119 & 1.107 & 0.282 & 1.389\\
0.133 & poisoned ($p_o=0.2$) & 1.024 & 1.014 & 0.037 & 1.051\\
0.267 & thermal ($p_o=0.335$) & 0.744 & 0.643 & 0.186 & 0.830\\
0.267 & poisoned ($p_o=0.2$) & 0.895 & 0.773 & 0.113 & 0.886\\
0.400 & thermal ($p_o=0.416$) & 0.532 & 0.374 & 0.103 & 0.477\\
0.400 & poisoned ($p_o=0.2$) & 0.728 & 0.512 & 0.100 & 0.612%

\end{tabular}
\end{ruledtabular}
\end{table}

\begin{table}[h]
\caption{\textbf{Thermal QFI of the chain model.} Thermal BdG state of the chain model, Eq.~(\ref{eq:s_bdgthermal}), for $N_L=300$, $\Delta/t=0.15$, $\tau=0.9$, and $\phi=0.9\pi$. The value at $T=0$ is $1.156$.}
\label{tab:gthermal}
\begin{ruledtabular}
\begin{tabular}{ccccc}
$k_BT/\Delta$ & $F_{\rm abs}$ & $F_{\rm eig}$ & $F_{\rm pop}$ & $F$\\
\hline
0.033 & 1.1558 & 1.1558 & 0.0003 & 1.1560\\
0.133 & 1.0819 & 1.0780 & 0.1274 & 1.2054\\
0.267 & 0.8717 & 0.8134 & 0.1068 & 0.9201\\
0.400 & 0.7476 & 0.6252 & 0.0628 & 0.6881%

\end{tabular}
\end{ruledtabular}
\end{table}

\section{Charge counting}
\subsection{Counting and phase contributions}
For $\ket\Psi=\sum_k\sqrt{p_k}e^{i\chi_k}\ket k$, one has $\langle\partial\Psi|\partial\Psi\rangle=\sum_k[(\partial\sqrt{p_k})^2+p_k(\partial\chi_k)^2]$ and $\langle\Psi|\partial\Psi\rangle=i\sum_kp_k\partial\chi_k$, because $\sum_k\sqrt{p_k}\,\partial\sqrt{p_k}=\frac12\partial\sum_kp_k=0$. Hence
\begin{equation}
F_{\rm out}=4\big[\langle\partial\Psi|\partial\Psi\rangle-|\langle\Psi|\partial\Psi\rangle|^2\big]=\sum_k\frac{(\partial p_k)^2}{p_k}+4\Big[\sum_kp_k(\partial\chi_k)^2-\Big(\sum_kp_k\partial\chi_k\Big)^2\Big],
\end{equation}
which is Eq.~(\ref{eq:counting}). A measurement in the basis $\{\ket k\}$ has the outcome distribution $p_k$ and hence the Fisher information $\mathcal I_{\rm count}$.

\subsection{Resonant Andreev reflection}
With $z=\delta+i\Gamma/2$ and $\Gamma=\Gamma_e+\Gamma_h$, the Andreev and normal reflection amplitudes are $r_{he}=-i\sqrt{\Gamma_e\Gamma_h}/z$ and $r_{ee}=[\delta+i(\Gamma_h-\Gamma_e)/2]/z$, with $|r_{ee}|^2+|r_{he}|^2=1$. Then $\partial_\delta(r_{ee},r_{he})=(i/z^2)(\Gamma_e,\sqrt{\Gamma_e\Gamma_h})$ and $\langle\Psi|\partial\Psi\rangle=i\Gamma_e/|z|^2$, so $F_{\rm out}=4(\Gamma_e\Gamma-\Gamma_e^2)/|z|^4=4\Gamma_e\Gamma_h/D^2$. With the Andreev probability $A=|r_{he}|^2=\Gamma_e\Gamma_h/D$, $\mathcal I_{\rm count}=(\partial A)^2/A(1-A)$, which gives Eq.~(\ref{eq:resonance}). The ratio $\mathcal I_{\rm count}/F_{\rm out}=\delta^2/[\delta^2+(\Gamma_h-\Gamma_e)^2/4]$ vanishes at resonance for $\Gamma_e\neq\Gamma_h$. For $\Gamma_e=\Gamma_h$ the Andreev reflection is perfect at resonance, and the ratio equals one for every $\delta$.

\subsection{Single and double charge transfers}
We consider charge-$e$ transfers at rate $g_1=1+0.8\lambda$ and charge-$2e$ transfers at rate $g_2=\frac12e^{-2\lambda}$ during a time $T_{\rm obs}=40$, at $\lambda=0.3$. The record that resolves individual events has Fisher information $T_{\rm obs}\sum_i(\partial_\lambda g_i)^2/g_i=64.55$. The distribution of the total transferred charge has Fisher information $1.600$, and a Gaussian distribution with the same mean and variance (Fano factor $1.307$) assigns $1.694$. The full counting statistics of a voltage-biased contact is treated in Sec.~\ref{sec:s_dyn}.

\section{Phase fluctuations of the biasing loop}
The convexity bound of Sec.~\ref{sec:loop} follows from Sec.~\ref{sec:s_mix} with weights $p_\sigma(\delta)\,d\delta$. For a loop mode with inductance $L_{\rm loop}$ and capacitance $C$ [Fig.~\ref{fig:schematic}(a)], $Z_0=\sqrt{L_{\rm loop}/C}$ and $\omega_0=1/\sqrt{L_{\rm loop}C}$, the flux is the coordinate of an oscillator of mass $C$, so $\langle\delta\Phi^2\rangle=(\hbar Z_0/2)\coth(\hbar\omega_0/2k_BT)$. With $\delta\phi=2\pi\delta\Phi/\Phi_0$ this gives $\sigma^2=(4\pi e^2Z_0/h)\coth(\hbar\omega_0/2k_BT)=(\pi Z_0/R_Q)\coth(\hbar\omega_0/2k_BT)$, which is Eq.~(\ref{eq:loopvar}). For $k_BT\gg\hbar\omega_0$ it becomes $\sigma^2=(2e/\hbar)^2L_{\rm loop}k_BT$, the classical result for an inductance in thermal equilibrium. A loop of $0.05$, $0.2$, and $1.5$\,nH then has $\sigma=0.08$, $0.16$, and $0.44$ at $1$\,K and $0.02$, $0.04$, and $0.10$ at $50$\,mK.

\emph{Limit set by slow fluctuations.} Let $x=\phi+\delta$, which is Gaussian with mean $\phi$ and variance $\sigma^2$. The averaged state is $\bar\rho(\phi)=\int dx\,p_\sigma(x-\phi)\rho(x)$. It is obtained from the random number $x$ by preparing the state $\rho(x)$, a step that does not depend on $\phi$. Such a step cannot increase the Fisher information, and $x$ carries the Fisher information $1/\sigma^2$ about $\phi$. Hence $F[\bar\rho]\leq1/\sigma^2$ for every junction. The argument requires that the fluctuations are slow and that the junction does not change them. Section~\ref{sec:s_dyn} shows where these conditions fail. For $\sigma=0.1$ and $0.3$ the limit is $100$ and $11$, compared with $15.1$ and $4.6$ for the pair at $\tau=0.99$ and $\phi=\pi$.

For the Andreev pair, the ground state of the two-level problem is described by the Bloch vector $\bm n(\phi)=(\sin\theta,0,\cos\theta)$, which rotates at the rate $\theta'=|O_{eg}|/E_A$, so that $F_{\rm pair}=\theta'^2$. Averaging over the fluctuations gives $\bar{\bm n}=\int d\delta\,p_\sigma(\delta)\bm n(\phi+\delta)$ and
\begin{equation}
F[\bar\rho]=|\partial_\phi\bar{\bm n}|^2+\frac{(\bar{\bm n}\cdot\partial_\phi\bar{\bm n})^2}{1-|\bar{\bm n}|^2},
\end{equation}
which we evaluate with 80-point Gauss--Hermite quadrature. The results are shown in Fig.~\ref{fig:counting}(b). This description requires $\omega_0\ll2E_A/\hbar$. Faster loop modes dress the junction, and the relevant quantity then becomes the QFI of the joint junction--loop state. For $\sigma\to0$ the result tends to $F_{\rm pair}$. A quantized treatment of the loop mode, including its stability, is given in Sec.~\ref{sec:s_dyn}.

\section{Finite-length junctions and the distribution of the phase}\label{sec:s_finite}
\subsection{Model}
A normal region of $L$ sites (hopping $t$, no pairing) is placed between the two BCS surfaces and coupled to them by barrier bonds with single-barrier transmissions $\tau_L$ and $\tau_R$ ($\tau_b$ when they are equal). The phase is carried by the two barrier bonds, with weight $\alpha$ on the left and $1-\alpha$ on the right bond ($\theta=w\phi/2$ in the notation of Sec.~S1). The coherence length is $\xi=2t/\Delta$ sites at half filling. With $\Delta=0.05t$, lengths $L\leq80$ correspond to $L/\xi\leq2$. The QFI is evaluated exactly with the solver described in Sec.~\ref{sec:s_numerics}.

\subsection{Dependence on the phase split}
Let $N_N$ be the electron number of the normal region and $U(\phi)=e^{-i\delta\phi N_N/2}$. Since $U$ multiplies every electron operator of the normal region by $e^{i\delta\phi/2}$, it shifts the phase of the left barrier bond by $+\delta\phi/2$ and that of the right barrier bond by $-\delta\phi/2$, so that $H_{\alpha+\delta}(\phi)=UH_\alpha(\phi)U^\dagger$. Equation~(\ref{eq:vertex_me}) with $Q\to-\delta N_N/2$ gives $O^{(\alpha+\delta)}_{n0}=O^{(\alpha)}_{n0}+\tfrac{i\delta}{2}(E_n-E_0)(N_N)_{n0}$, and therefore
\begin{equation}
F(\alpha+\delta)=F(\alpha)-4\delta\sum_{n\neq0}\frac{\im[O^{(\alpha)*}_{n0}(N_N)_{n0}]}{E_n-E_0}+\delta^2\Var(N_N),
\label{eq:s_alpha}
\end{equation}
which is Eq.~(\ref{eq:alpha}). The curvature is the ground-state charge variance of the normal region. It is the same for all $\alpha$, because $U$ commutes with $N_N$. Equivalently, for the two-parameter family $e^{i\chi N_N}\ket{0(\phi)}$ the QFI matrix has $F_{\chi\chi}=4\Var(N_N)$, and the minimum over $\alpha$ is the Schur complement $F_{\min}=F_{\phi\phi}-F_{\phi\chi}^2/F_{\chi\chi}$. $F_{\min}$ is therefore the QFI for $\phi$ when the phase $\chi$ of the normal region is an unknown nuisance parameter.

\begin{figure}[t]
\includegraphics[width=0.8\textwidth]{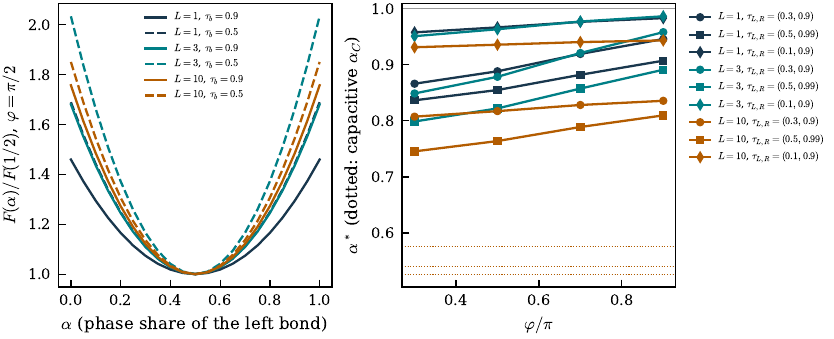}
\caption{\textbf{Distribution of the phase between the two barriers.} (a) $F(\alpha)/F(1/2)$ versus the share $\alpha$ of the left barrier bond for symmetric barriers, with $L=1$, 3, and 10, $\tau_b=0.9$ and 0.5, and $\phi=\pi/2$. Every curve is an exact parabola with curvature $\Var(N_N)$. (b) Minimizing share $\alpha^*$ versus $\phi$ for asymmetric barriers $(\tau_L,\tau_R)$ and $L=1$, 3, and 10. Dotted lines show the capacitive division $\alpha_C$ for $d_0=0.3$\,nm.}
\label{fig:s_alpha}
\end{figure}

Numerically, $F(\alpha)$ is quadratic to $1.3\times10^{-13}$ over 21 values of $\alpha$, and its curvature equals $\Var(N_N)$ from exact diagonalization to $2\times10^{-13}$. For each $\alpha$, $F$ equals the $\omega^{-1}$ moment of the absorption of the $\alpha$-weighted current $\sum_bw_bI_b$ to $4.8\times10^{-8}$. Here the bond currents $I_b$ are built independently. The check covers 252 points with $L=1$, 3, and 10, $\tau_b=0.5$ and 0.9, and $\phi=0.5\pi$ and $0.9\pi$. For symmetric barriers $\alpha^*=1/2$, as required by symmetry, and $F(0)=F(1)=(1.17\text{--}2.42)\,F(1/2)$ [Fig.~\ref{fig:s_alpha}(a)]. For asymmetric barriers, $(\tau_L,\tau_R)=(0.3,0.9)$, $(0.5,0.99)$, and $(0.1,0.9)$, the minimum moves toward the more opaque barrier, $\alpha^*=0.75$--$0.99$. $\alpha^*$ increases with $\phi$ and decreases with $L$, and $F_{\min}/F(1/2)=0.24$--$0.82$ [Fig.~\ref{fig:s_alpha}(b)].

\subsection{Phase share in a driven measurement}
For a point contact between electrodes with fixed gaps the whole phase difference drops across the contact bonds, and no division between barriers arises (main text, Sec.~\ref{sec:gauge}).
A measurement that drives the junction with an ac voltage couples to the $\alpha$-weighted current, with $\alpha$ fixed by the capacitive division of the voltage across the two barriers, $\alpha_C=C_R/(C_L+C_R)$. The response of the electrons in the normal region to this drive is part of the Hamiltonian. Its $\omega^{-1}$ absorption moment measures $F(\alpha_C)$. For plate-capacitor barriers of thickness $d_i=d_0+\ln(1/\tau_i)/2\kappa$ with $\kappa=1$\,\AA$^{-1}$, $\alpha_C=0.53$--$0.58$ for $d_0=0.3$\,nm and $0.92$--$0.99$ for pure tunnel barriers ($d_0\to0$). A more realistic estimate comes from axisymmetric finite-element electrostatics of the tip apex (sphere-capped cone of radius 1--10\,nm), an island (adatom chain, molecule, or thin film of 0.5--5\,nm), and the substrate, with gaps of 0.2--1\,nm and a Thomas--Fermi quantum capacitance of the island in series. Over 576 geometries it gives $\alpha_C=0.42$--$0.91$ with median 0.69 [Fig.~\ref{fig:s_round2}(a)]. The quantum capacitance shifts $\alpha_C$ by $-0.03$ to $+0.008$. For $L=20$ and $\tau_b=0.5$, where $\alpha^*=1/2$ and $F(\alpha)$ is quadratic to $2\times10^{-15}$, these geometries give $F(\alpha_C)/F_{\min}=1.00$--$1.69$, with median 1.11--1.15 depending on $\phi$. Three-dimensional finite elements of chains of 3, 5, and 9 adatoms under tips of radius 2 and 5\,nm, on axis and up to 1\,nm off axis, give $\alpha_C=0.52$--$0.77$ (median 0.65, 72 geometries). This lies inside the axisymmetric range. An off-axis tip raises $\alpha_C$ by 0.007--0.097, and the corresponding $F(\alpha_C)/F_{\min}$ is 1.002--1.28. $\alpha_C$ is thus set by the electrostatics, not by the spectrum, and it generally differs from $\alpha^*$. Consider a flux-biased equilibrium state whose normal region exchanges charge with the leads. Only the total phase is then fixed. Without access to the charge or the phase of the normal region, the relevant quantity is $F_{\min}$. A point contact between electrodes with fixed gaps has no normal region, and its QFI is unique.

\subsection{Results for finite length}
\begin{figure}[t]
\includegraphics[width=\textwidth]{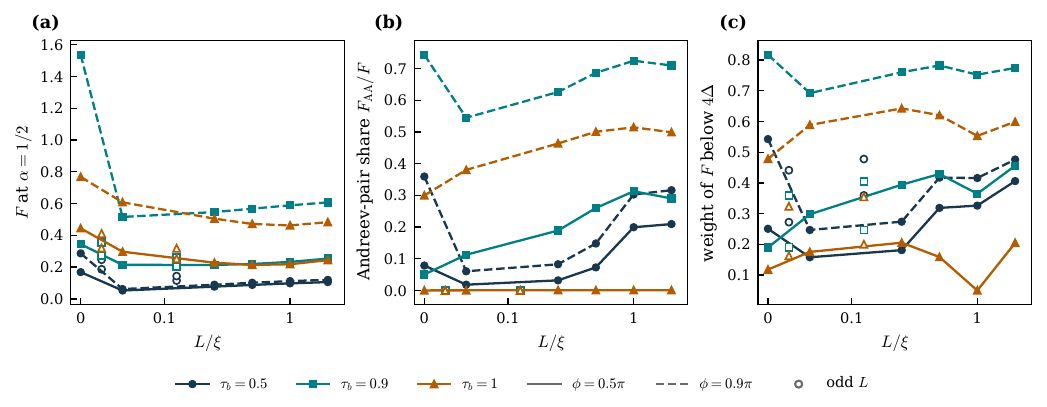}
\caption{\textbf{Finite-length junctions.} Junctions at $\alpha=1/2$ and $\Delta=0.05t$, versus $L/\xi$. (a) QFI. (b) Andreev-pair share $F_{\rm AA}/F$. (c) Weight of $F$ below $4\Delta$. Results are shown for $\tau_b=0.5$, 0.9, and 1.0 at $\phi=0.5\pi$ (solid) and $0.9\pi$ (dashed). Lines join even $L$. Open symbols show odd $L$, where the pair term vanishes by symmetry.}
\label{fig:s_finite}
\end{figure}

Figure~\ref{fig:s_finite} shows $F$, the Andreev-pair share, and the weight below $4\Delta$ at $\alpha=1/2$.
\begin{itemize}
\item \emph{Andreev-pair share.} For odd $L$ with a symmetric phase split the Andreev-pair term vanishes, a selection rule of the reflection-symmetric junction. At $\tau_b=1$ it stays below 0.07 for $\phi\leq0.8\pi$, as for a point contact, where $F_{\rm pair}\propto1-\tau$. Closer to $\phi=\pi$ it rises steeply, because the transmission at the Andreev energy lies slightly below one and the level approaches zero energy. For $\tau_b<1$ the pair share grows with $L/\xi$, to a median of 0.19--0.34 at $L/\xi=1$--2, where up to eight Andreev levels are present.
\item \emph{Continuum.} The continuum parts $F_{\rm Ac}+F_{\rm cc}$ carry a median of 66--100\% of $F$ at every $L/\xi\leq2$, and the weight below $4\Delta$ stays between 0.05 and 0.48. High barrier transmission near $\phi=\pi$ is the exception. At $\tau_b=0.9$ and $L\geq20$ the Andreev pairs carry more than half of $F$ for $\phi\geq0.7\pi$ and up to 75\% at $\phi=\pi$. At $\tau_b=1$ and even $L\geq10$ they carry about half of $F$ at $\phi=0.9\pi$ and nearly all of it at $\phi=\pi$.
\item \emph{Bounds.} The sum-rule bounds hold at every point but become less tight. The median ratio of the upper to the lower bound grows from 17--33 at $L=0$ to 26--91 at $L/\xi=2$.
\item \emph{Singular points.} At odd $L$ and $\phi=\pi$ an Andreev level sits at zero energy, the ground state is degenerate, and $F$ diverges. These 18 parameter points are excluded.
\end{itemize}

For $L\geq20$ with opaque barriers, the continuum contains narrow resonances, with widths down to $1.6\times10^{-6}t$. An adaptive quadrature with breakpoints at the complex poles of the device Green's function resolves them (Sec.~\ref{sec:s_numerics}). The spectral normalization is then exact to $10^{-13}$ at all 888 high-resolution points, $F$ is unchanged by doubling the base grid ($<3\times10^{-13}$), and $F$ agrees with exact diagonalization of finite leads to $10^{-13}$.

\subsection{Finite temperature}
The thermal QFI of a junction with a normal region follows from the spectral form of Eq.~(\ref{eq:gausT}). Pairs of spectral weights at energies $E$ and $E'$ enter with the kernel $2(f-f')\tanh[\beta(E'-E)/2]/(E-E')^2$, and the populations of the bound states give $F_{\rm pop}$. This state is grand canonical. The state at fixed parity is treated in Sec.~\ref{sec:s_parity}. For $L=0$ the result reproduces the finite-chain calculation of Sec.~S7 to $9\times10^{-12}$.

Over $k_BT=(0.02$--$0.5)\Delta$ for $L=0$, 5, and 20 ($\Delta=0.05t$, 156 points), $F(T)/F(0)$ ranges from 0.48 to 56 [Fig.~\ref{fig:s_round2}(b)]. A finer temperature grid (step $0.02\Delta$) places the maximum at 61, for $L=5$, $\tau_b=0.5$, and $\phi=0.9\pi$ at $k_BT=0.04\Delta$. There an Andreev level close to zero energy is thermally populated. Its phase-dependent energy imprints $\phi$ on the populations, and the population term carries up to 98\% of $F$. Table~\ref{tab:s_thermal_L} lists the values at $k_BT=0.5\Delta$.

\begin{table}[h]
\caption{\textbf{Thermal QFI of extended junctions.} Junctions with a normal region of $L$ sites at $k_BT=0.5\Delta$ ($\Delta=0.05t$). The columns give the ground-state and thermal values, their ratio, and the share of the population term.}
\label{tab:s_thermal_L}
\begin{ruledtabular}
\begin{tabular}{ccccccc}
$L$ & $\tau_b$ & $\phi/\pi$ & $F(0)$ & $F(T)$ & $F(T)/F(0)$ & $F_{\rm pop}/F$\\
\hline
0 & 0.5 & 0.5 & 0.168 & 0.217 & 1.29 & 0.09\\
0 & 0.5 & 0.9 & 0.287 & 0.257 & 0.90 & 0.01\\
0 & 0.9 & 0.5 & 0.344 & 0.518 & 1.50 & 0.20\\
0 & 0.9 & 0.9 & 1.537 & 0.741 & 0.48 & 0.08\\
5 & 0.5 & 0.5 & 0.116 & 0.290 & 2.51 & 0.43\\
5 & 0.5 & 0.9 & 0.144 & 0.387 & 2.69 & 0.59\\
5 & 0.9 & 0.5 & 0.203 & 0.434 & 2.14 & 0.37\\
5 & 0.9 & 0.9 & 0.259 & 0.632 & 2.44 & 0.56\\
20 & 0.5 & 0.5 & 0.088 & 0.101 & 1.15 & 0.02\\
20 & 0.5 & 0.9 & 0.101 & 0.103 & 1.01 & 0.00\\
20 & 0.9 & 0.5 & 0.220 & 0.287 & 1.31 & 0.20\\
20 & 0.9 & 0.9 & 0.568 & 0.316 & 0.56 & 0.02\\
\end{tabular}
\end{ruledtabular}
\end{table}

\subsection{Fixed parity}\label{sec:s_parity}
Quasiparticle poisoning is often slow on the time scale of a measurement. The relevant state then has fixed fermion parity. For infinite leads a parity projection of the full Gibbs state has no effect, because the number of thermally excited continuum quasiparticles is extensive. We therefore fix the parity of the subgap sector. All subgap many-body states are enumerated exactly at fixed parity, counting both quasiparticle species. The bound--continuum and continuum--continuum terms use the kernel of Eq.~(\ref{eq:gausT}) with the projected occupations of the bound levels. This step is an approximation. Fixed-parity many-body exact diagonalization of short chains with up to 16 quasiparticle modes confirms it to $5\times10^{-7}$ for $k_BT\leq0.1\Delta$. At $k_BT=0.3\Delta$ the deviation reaches $5\times10^{-2}$. Equation~(\ref{eq:parity}) holds to $3\times10^{-14}$ at all 360 points, which cover $L=0$, 5, and 20, $\tau_b=0.5$ and 0.9, $\phi=0.5\pi$ and $0.9\pi$, $k_BT=(0.02$--$0.3)\Delta$, and both parities.

\begin{figure}[h]
\includegraphics[width=\columnwidth]{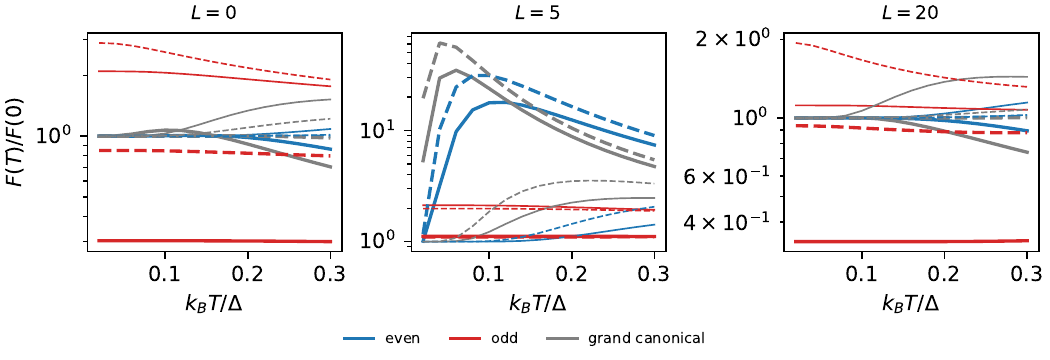}
\caption{\textbf{QFI at fixed parity.} Thermal QFI relative to the ground-state value for junctions with a normal region of $L=0$, 5, and 20 sites ($\Delta=0.05t$). Blue lines show even parity, red lines odd parity, and gray lines the grand-canonical state. Line styles distinguish $\tau_b=0.5$ and 0.9 and $\phi=0.5\pi$ and $0.9\pi$.}
\label{fig:s_parity}
\end{figure}

Fixing the parity removes most of the large enhancement (Fig.~\ref{fig:s_parity}). For $L=5$, $\tau_b=0.5$, and $\phi=0.9\pi$, the grand-canonical $F(T)/F(0)$ reaches 61 at $k_BT=0.04\Delta$. At even parity it reaches 31 at $k_BT=0.1\Delta$. At odd parity it stays at 1.1. Most of the grand-canonical enhancement, up to $94\%$, comes from the parity-switching term $(\partial_\phi p_e)^2/(p_ep_o)$ of Eq.~(\ref{eq:parity}). In the even sector the near-zero level can be populated only together with a second quasiparticle. In the odd sector the extra quasiparticle already occupies it, so its phase-dependent energy no longer imprints $\phi$ on the populations. Neither parity always gives the larger QFI. The odd sector is larger at $48\%$ of the 180 pairs of points, and $F_{\rm odd}/F_{\rm even}$ ranges from 0.035 to 2.9.

\section{Magnetic impurity, multichannel and three-dimensional contacts, and unequal gaps}\label{sec:s_ysr}
A classical spin on the substrate contact site of the chain model adds the collinear exchange $J(n_\uparrow-n_\downarrow)$. It enters the reduced Nambu basis as $J\cdot1$ (Sec.~S1) and produces a pair of Yu--Shiba--Rusinov levels whose energies differ in magnitude. The QFI is evaluated with the same solver.

\begin{figure}[t]
\includegraphics[width=\textwidth]{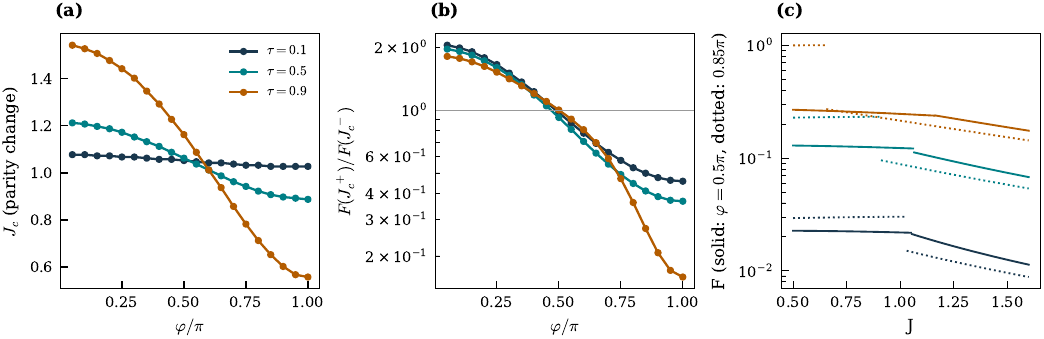}
\caption{\textbf{Magnetic impurity at the contact.} Classical spin on the contact site ($\Delta=0.1t$). (a) Exchange $J_c$ of the ground-state parity change versus $\phi$ for $\tau=0.1$, 0.5, and 0.9. (b) Jump of the QFI at the parity change, $F(J_c^+)/F(J_c^-)$. (c) $F$ versus $J$ at $\phi=0.5\pi$ (solid) and $0.85\pi$ (dotted).}
\label{fig:s_ysr}
\end{figure}

For each $(\tau,\phi)$ exactly one ground-state parity change occurs as $J$ increases. It lies at $J_c$ between $0.56t$ and $1.54t$ for $\Delta=0.1t$, resolved to $\delta J=0.005t$. $J_c$ decreases with $\phi$ at $\tau=0.9$ and is nearly independent of $\phi$ at $\tau=0.1$ [Fig.~\ref{fig:s_ysr}(a)]. The occupied set changes at $J_c$, and $F$ jumps. The ratio $F(J_c^+)/F(J_c^-)$ decreases from 2.05 at small $\phi$ to 0.16 at $\phi=\pi$, crossing 1 near $\phi\approx0.55\pi$ [Fig.~\ref{fig:s_ysr}(b,c)]. $J=0$ reproduces the chain model exactly, the coarse and fine $J$ grids agree to $6\times10^{-15}$, and exact diagonalization agrees to $10^{-11}$.

For multichannel contacts, the surface sites of $n$ tip and $n$ substrate chains were coupled by $T=U\,{\rm diag}(t_1,\dots,t_n)\,V^T$ with random orthogonal $U$ and $V$ (36 points, up to four channels). The QFI equals the sum of the single-channel values to $8.9\times10^{-16}$. This confirms $F=\sum_iF(\tau_i)$ and $g_N=\sum_i\tau_i$ for identical leads with arbitrary channel mixing.

\begin{figure*}[t]
\includegraphics[width=\textwidth]{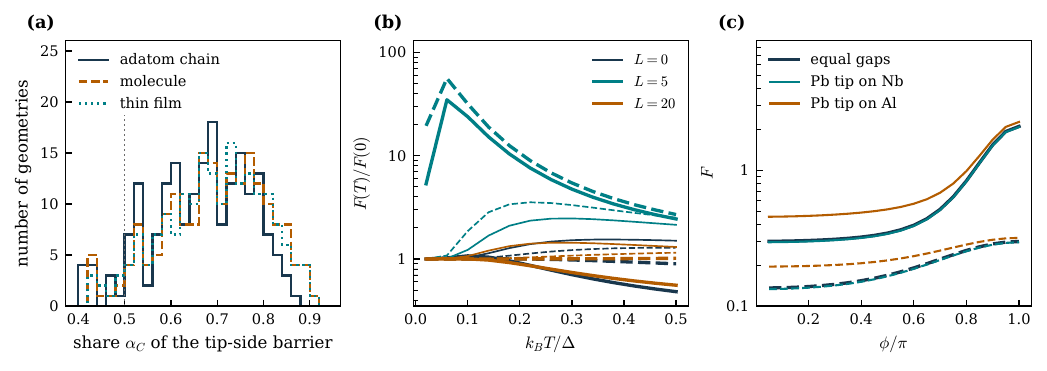}
\caption{\textbf{Phase share, finite temperature, and unequal gaps.} (a) Electrostatic share $\alpha_C$ of the phase drop on the tip-side barrier for 576 tip--island--substrate geometries, by type of island. The dotted line marks symmetric division. (b) Ratio of the thermal to the ground-state QFI for junctions with a normal region of $L=0$, 5, and 20 sites ($\Delta=0.05t$). Solid lines show $\tau_b=0.9$ and dashed lines $\tau_b=0.5$. Thick lines show $\phi=0.9\pi$ and thin lines $\phi=0.5\pi$. (c) QFI of the chain model with equal gaps and with the gap ratios of a Pb tip on Nb and on Al ($\Delta_{\rm tip}=0.05t$). Solid lines show $\tau=0.9$ and dashed lines $\tau=0.5$.}
\label{fig:s_round2}
\end{figure*}

Leads with different gaps model a Pb tip on Nb ($\Delta_{\rm sub}/\Delta_{\rm tip}=1.11$) or on Al (0.133), with $\Delta_{\rm tip}=0.05t$ (240 points). Bound states are then sought below the smaller gap, and the continuum quadrature is split at every gap and band edge. A gap ratio of 1 reproduces the chain model to $5.4\times10^{-15}$. Relative to equal gaps at the same $(\tau,\phi)$, $F$ changes by factors of 0.978--1.002 (median 0.985) for a Pb tip on Nb and 1.063--1.570 (median 1.315) for a Pb tip on Al [Fig.~\ref{fig:s_round2}(c)]. The sum-rule bounds hold at every point.

\subsection{Three-dimensional point contacts}\label{sec:s_3d}
A realistic STM apex has several channels, and its electrodes are three-dimensional. We model the tip and the substrate as simple-cubic BCS half-spaces ($t=1$, $\mu=-1$, $\Delta=0.1$). An apex cluster of 1, 3, or 5 atoms joins them through contact bonds $t_c=0.3$, 0.6, or 1, and the phase sits on these bonds. For each in-plane momentum, the surface Green's function of a half-space follows from Sancho--Rubio decimation. A two-dimensional Brillouin-zone sum gives the real-space self-energies of the contact sites, with $128\times128$ points ($512\times512$ for the logarithmic slope). The QFI is then evaluated exactly with these matrix-valued self-energies. A cross-section of a single chain reproduces the chain model to $10^{-10}$. Dense exact diagonalization of small three-dimensional clusters agrees to $10^{-6}$. Doubling the $k$ grid changes $F$ by at most $2\times10^{-7}$.

\begin{figure*}[t]
\includegraphics[width=\textwidth]{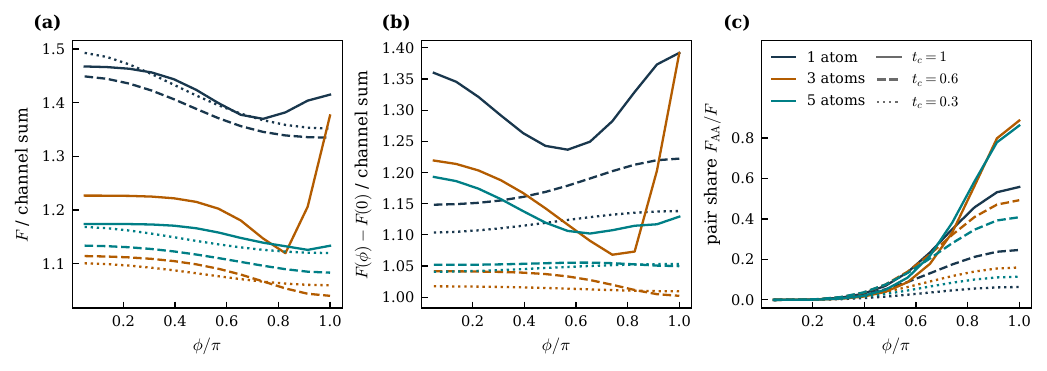}
\caption{\textbf{QFI of three-dimensional point contacts.} Apices of 1 (navy), 3 (orange), and 5 (teal) atoms at $\Delta=0.1t$, uniform gap. (a) $F$ relative to the channel sum $\sum_iF_{\rm 1ch}(\tau_i)$. (b) The same ratio for the phase-dependent part $F(\phi)-F(0)$. (c) Share of the Andreev pair, with degenerate subgap levels counted separately. Solid, dashed, and dotted lines correspond to $t_c=1$, 0.6, and 0.3.}
\label{fig:s_3d}
\end{figure*}

The normal-state transmissions follow from the Caroli formula (Table~\ref{tab:s_3d}). One, three, and five apex atoms give one, three, and five channels, with $g_N=0.089$--$3.36$. Three results follow (Fig.~\ref{fig:s_3d}). First, the logarithmic slope at $\phi=0$ equals $g_N/\pi^2$ to within $0.7$--$2.2\%$ for $\Delta=0.1$, 0.05, and 0.025. Second, the phase-dependent part $F(\phi)-F(0)$ deviates from the channel sum $\sum_i[F_{\rm 1ch}(\tau_i,\phi)-F_{\rm 1ch}(\tau_i,0)]$, where $F_{\rm 1ch}(\tau,\phi)$ is the QFI of the single-channel chain contact of transmission $\tau$, by 0.2--39\% at $\Delta=0.1t$. This deviation halves each time $\Delta$ is halved, for example 12\%, 6\%, and 3\% for one atom at $t_c=0.3$. It comes from the energy dependence of the channels across the gap and vanishes for realistic $\Delta/t$. Third, the absolute $F$ exceeds $\sum_iF_{\rm 1ch}(\tau_i)$ by 4--49\%. Most of this excess is the phase-independent constant of the logarithmic term, which depends on the band of the electrodes. The pair share and the weight below $4\Delta$ are similar for 1, 3, and 5 atoms. They are set by the most open channel near $\phi=\pi$, not by the number of atoms. A five-atom apex has a twofold degenerate Andreev pair, which belongs to the two-dimensional representation of the fourfold symmetry of the apex. Its two states must be counted separately when the residues are computed. Counting them separately matters for the split of $F$ into its parts, but not for $F$ itself.

We also solved for the gap self-consistently in a region of radius four sites around the contact, with the attraction fixed by the bulk gap. At $\phi\neq0$ the contact carries a supercurrent. The gap then becomes complex, and part of the phase drops inside the electrodes. At $\phi=0.5\pi$ the contact bonds carry about 90\% of the phase difference for $t_c=0.3$, 63--68\% for $t_c=0.6$, and 25--32\% for $t_c=1$. At $\phi=0.9\pi$ these shares are 98\%, 89--91\%, and 36--44\%. For $t_c=1$ the apex atoms are coupled equally strongly to both sides, and their gap takes a phase halfway between the two electrodes. Near $\phi=\pi$ the gap at the contact is suppressed by up to 34\%. The self-consistent Hamiltonian depends on $\phi$ through the bond phases and through $\Delta_i(\phi)$, so the vertex must be the total derivative. Omitting $d\Delta_i/d\phi$ underestimates $F$ by up to 73\%. With the total vertex, self-consistency changes $E_A$ by up to $\pm14\%$ and $F$ by $-16\%$ to $+290\%$. The large changes occur near $\phi=\pi$, where the pair term makes $F\propto E_A^{-4}$. For $\phi\leq0.65\pi$ the change is at most 5.4\% for $t_c\leq0.6$ and at most 9.5\% for $t_c=1$. At $\phi=\pi$ it reaches 6\%, 44\%, and 290\% for $t_c=0.3$, 0.6, and 1. These values refer to the equilibrium states at each $\phi$. A drive at frequencies comparable to $\Delta/\hbar$ also excites the gap itself, so for a self-consistent gap the sum rules of Eq.~(\ref{eq:sumrules}) hold only approximately with the static vertex.

\begin{table*}[t]
\caption{\textbf{Channels of three-dimensional point contacts.} Normal-state transmission eigenvalues (Caroli formula, $\mu=-1$).}
\label{tab:s_3d}
\begin{ruledtabular}
\begin{tabular}{cccc}
Apex & $t_c=0.3$ & $t_c=0.6$ & $t_c=1.0$\\
\hline
1 atom & 0.089 & 0.326 & 0.675\\
3 atoms & 0.247, 0.105, 0.010 & 0.693, 0.377, 0.044 & 0.966, 0.743, 0.147\\
5 atoms & 0.196, 0.129, 0.105, 0.105, 0.0006 & 0.631, 0.473, 0.377, 0.377, 0.002 & 0.977, 0.888, 0.743, 0.743, 0.007\\
\end{tabular}
\end{ruledtabular}
\end{table*}

\section{Driven Andreev levels, counting statistics, a quantized loop, and an interacting dot}\label{sec:s_dyn}
\subsection{Driven Andreev levels}
The Andreev levels ($g$, $e$, and the phase-inert odd doublet) are driven by $\delta\phi(t)=a\cos\omega t$ through the physical matrix element, Eq.~(\ref{eq:pairel_t}), in the rotating-wave approximation. The model includes relaxation $e\to g$ at rate $\Gamma_1$, poisoning into the odd doublet at rate $\Gamma_{\rm in}$, and unpoisoning at rate $\Gamma_{\rm out}$. At weak drive the absorbed power follows the golden rule to $2.2\times10^{-13}$, and the thermal limit reproduces the Andreev-level model of Sec.~S7.

The period-averaged steady state has QFI $F=F_{\rm eig}+F_{\rm pop}$ and absorption estimate $F_{\rm abs}=(p_g-p_e)F_{\rm pair}$. The drive frequency is held fixed when $\phi$ changes, so the detuning $\hbar\omega-2E_A(\phi)$ changes with $\phi$.

\begin{figure}[t]
\includegraphics[width=\textwidth]{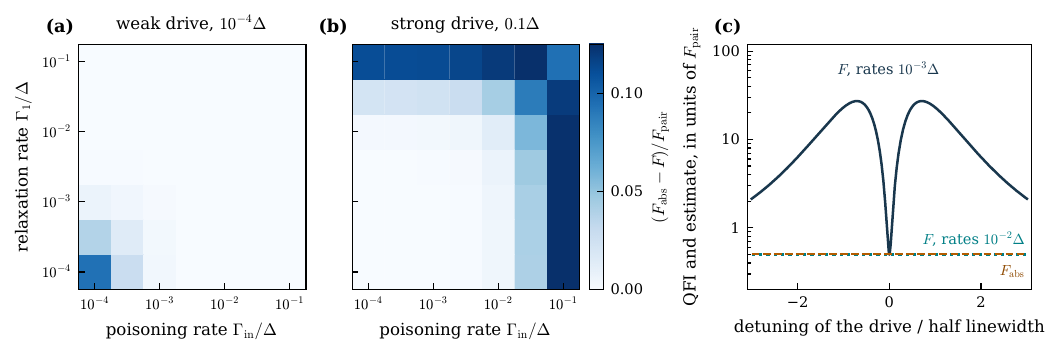}
\caption{\textbf{Driven Andreev levels.} Andreev levels at $\tau=0.9$ and $\phi=0.9\pi$ with $\Gamma_{\rm out}=\Gamma_{\rm in}$. (a), (b) Resonant drive with Rabi energy $a|O_{eg}|=10^{-4}\Delta$ and $0.1\Delta$. The color shows how much the absorption estimate exceeds the QFI of the steady state, $(F_{\rm abs}-F)/F_{\rm pair}$, versus the poisoning rate $\Gamma_{\rm in}$ and the relaxation rate $\Gamma_1$. (c) QFI versus the detuning of a weak drive ($10^{-4}\Delta$), in units of the half-width $\gamma$, for $\Gamma_1=\Gamma_{\rm in}=10^{-3}\Delta$ (solid) and $10^{-2}\Delta$ (dotted). The dashed line is the absorption estimate, which is nearly the same for both.}
\label{fig:s_kin}
\end{figure}

\emph{Resonant drive.} At exact resonance the populations are stationary with respect to the detuning, and $F_{\rm pop}$ is small. We set $\Gamma_{\rm out}=\Gamma_{\rm in}$. Over 343 combinations of drive and rates, $F-F_{\rm abs}$ then lies between $-0.125F_{\rm pair}$ and $-1.7\times10^{-7}F_{\rm pair}$. The absorption estimate exceeds the QFI, most strongly where relaxation is slow and poisoning or the drive is strong [Fig.~\ref{fig:s_kin}(a,b)].

\emph{Detuned drive.} Away from resonance the populations follow the detuning, and $F_{\rm pop}$ can dominate [Fig.~\ref{fig:s_kin}(c)]. For a weak drive with Rabi energy $a|O_{eg}|=10^{-4}\Delta$ and rates of $10^{-3}\Delta$, $F$ rises from $0.50F_{\rm pair}$ at resonance to $24F_{\rm pair}$ at a detuning of half the half-width $\gamma=(\Gamma_1+2\Gamma_{\rm in})/2$. The absorption estimate stays at $0.50F_{\rm pair}$. For rates of $10^{-2}\Delta$ the line is ten times broader, and $F$ changes by less than $1\%$. For a given population of the excited state, $F_{\rm pop}$ scales as $(\partial_\phi E_A/\gamma)^2$. A narrow line is therefore a sensitive detector of $\phi$.

\subsection{Full counting statistics}
The Levitov--Lesovik formula for a voltage-biased single-channel contact gives the distribution of transferred charge (normalized to $2.5\times10^{-14}$) and reproduces Eq.~(\ref{eq:resonance}) in the single-level limit to $10^{-8}$.

For a normal--superconductor contact, the superconducting phase $\phi_S$ enters only the phase of the Andreev amplitude, so every counting record has exactly zero Fisher information about $\phi_S$. This is required by gauge invariance, because the phase of a single superconductor has no meaning without a reference. Each subgap scattering attempt nevertheless carries $4A(1-A)$ in the output state. That information becomes accessible only with a phase reference, such as a second superconductor, which is the situation of the phase-biased junction.

For the transmission $\tau$, the output-state QFI exceeds the event-resolved counting information of the same subgap attempts by 2.5--11\%. Resolving individual events gains up to 17\% over recording only the total transferred charge.

\subsection{Quantized loop mode}
The Andreev pair is coupled to the loop mode through the phase, $H=H_A(\phi+\phi_{\rm zpf}X)+\hbar\omega_0a^\dagger a$, with $X=a+a^\dagger$, $\phi_{\rm zpf}^2=\pi Z_0/R_Q$, and $H_A$ written with the physical vertex. Expanding $-E_A(\phi+\phi_{\rm zpf}X)$ to second order in $X$ shows that the mode is stable only if $2E_A''\phi_{\rm zpf}^2<\hbar\omega_0$. With $\hbar\omega_0/2\phi_{\rm zpf}^2=(\hbar/2e)^2/L_{\rm loop}$ this condition is $L_{\rm loop}<|L_A|$, where $L_A^{-1}=-(2e/\hbar)^2E_A''$ is the inverse inductance of the Andreev ground state. This is the well-known condition for a superconducting ring with a weak link to respond to the flux without hysteresis~\cite{RifkinDeaver1976}. At $\phi=\pi$, $E_A''=\tau\Delta/4\sqrt{1-\tau}$.

When the condition fails, the loop potential is a double well and the ground state becomes a near-degenerate doublet. The reduced QFI, which reaches up to $10^{13}F_{\rm pair}$ there, then signals bistability rather than enhanced sensitivity. At $\tau=0.99$ and $\phi=\pi$, 403 of 728 grid points ($\omega_0/2E_A=10^{-2}$--3, $Z_0=1$--$500\,\Omega$) are unstable.

\begin{figure}[t]
\includegraphics[width=0.6\textwidth]{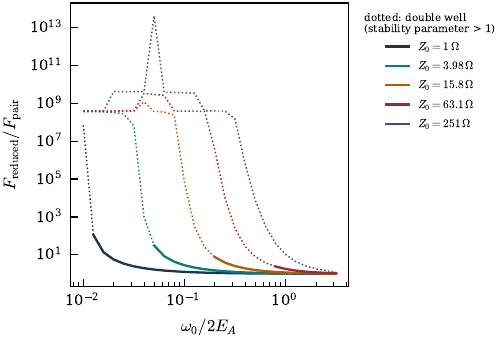}
\caption{\textbf{Junction coupled to a quantized loop mode.} Reduced pair QFI, relative to $F_{\rm pair}$, versus $\omega_0/2E_A$ for $Z_0=1$--$251\,\Omega$ ($\tau=0.99$, $\phi=\pi$). Dotted lines mark the unstable region, $2E_A''\phi_{\rm zpf}^2>\hbar\omega_0$, where the loop potential is a double well.}
\label{fig:s_loop}
\end{figure}

In the stable region the reduced QFI tends to $F_{\rm pair}$ for fast modes and grows to at most $110F_{\rm pair}$ near the stability boundary (Fig.~\ref{fig:s_loop}). At 44 of the 325 stable points it exceeds $1/\phi_{\rm zpf}^2$, the limit of Sec.~S9. All of these points have $L_{\rm loop}>0.95|L_A|$, where the junction softens the loop, or $\hbar\omega_0>E_A$, where the fluctuations are too fast to blur the phase. For $\hbar\omega_0\leq0.2E_A$ and $L_{\rm loop}<|L_A|/2$ the reduced QFI stays below $0.14/\phi_{\rm zpf}^2$. The Gaussian average of Sec.~S9 holds in the window $E_A'\phi_{\rm zpf}\ll\hbar\omega_0\ll2E_A$. The Fock-space cutoff is converged to $7.6\times10^{-9}$ in the stable region.

\subsection{Interacting quantum dot}\label{sec:s_dot}
A quantum dot with charging energy is the simplest junction with interactions. We consider a level $\varepsilon_d=-U/2$ with interaction $U$. It is coupled with rates $\Gamma_L$ and $\Gamma_R$ to two BCS leads with gap $\Delta$, where $\Gamma=\Gamma_L+\Gamma_R=0.02t$. The phase sits on the two dot--lead bonds with weights $\alpha$ and $1-\alpha$. The leads are mapped onto Wilson chains with discretization $\Lambda=2$ and four $z$ shifts. The ground states of the even and odd sectors are found separately by the density-matrix renormalization group (DMRG), with bond dimension 64 and chains of 28 sites. $F$ follows from the fidelity of neighboring ground states with Richardson extrapolation. The discretization is coarse at high energies. This affects $F$ little, because the transmission through the dot falls off above $\Gamma$ and cuts off the logarithmic term of Eq.~(\ref{eq:uv}) there. At $U=0$, $F$ agrees with the exact noninteracting solution to $0.3\%$, and $F(\phi)-F(0)$ agrees to $7\times10^{-4}$. Doubling the bond dimension and the chain length changes $F(\phi)-F(0)$ by at most $8\times10^{-4}$. The scan covers $U/\Gamma=0$, 2, 5, and 10, $\Delta/\Gamma=0.1$, 0.5, and 2, $\Gamma_L/\Gamma_R=1$ and 3, and 11 phases (264 points).

As $U$ grows, the ground state changes from even to odd parity. Across this 0--$\pi$ transition the ground-state QFI jumps by factors between 0.16 and 1.52 (Table~\ref{tab:s_dot_jump}). This lies within the range found for a magnetic impurity (0.16--2.05, Sec.~\ref{sec:s_ysr}), and the trend is the same. The jump ratio exceeds 1 for crossings at small $\phi$ and falls below 1 near $\phi=\pi$. The positions of the crossings agree with Refs.~\cite{Bauer2007,MartinRodero2011} within the discretization accuracy. Near $\phi=\pi$ the excited sector needs care. At symmetric coupling two of its states are degenerate at $\pi$, so we follow the branch by its overlaps with neighboring phases. The crossing at $U=2\Gamma$ and $\Delta/\Gamma=0.1$ then lies at $\phi_c=0.935\pi$, with a jump ratio of 0.94. Doubling the bond dimension changes both sectors there by about 1\%, and the chain length has no effect. At $\phi=\pi$ itself and $\Delta/\Gamma=0.1$ the excited even sector is not converged in chain length, so we quote no value there.

\begin{figure*}[t]
\includegraphics[width=\textwidth]{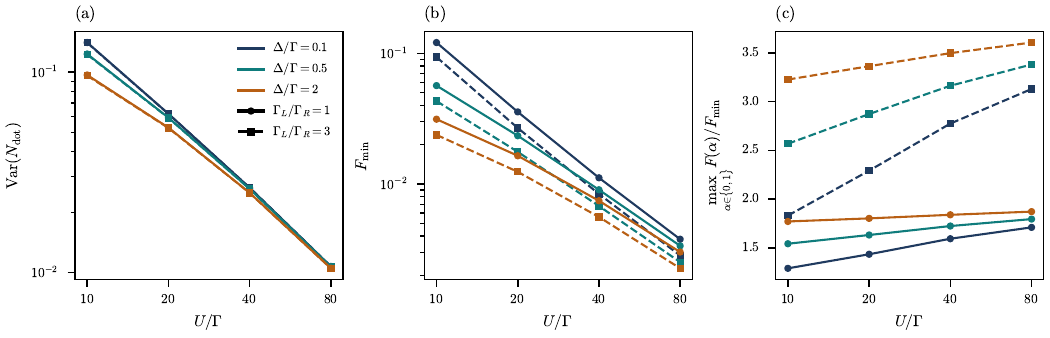}
\caption{\textbf{Phase split in deep Coulomb blockade.} Interacting dot at $\phi=\pi/2$ ($\varepsilon_d=-U/2$, $\Gamma=0.02t$). (a) Charge variance of the dot, which equals the curvature of $F(\alpha)$. (b) Minimal QFI $F_{\min}$. (c) Largest ratio $F(\alpha)/F_{\min}$ at the extreme splits $\alpha=0$ and 1. Colors distinguish $\Delta/\Gamma$. Solid lines with circles show $\Gamma_L/\Gamma_R=1$, and dashed lines with squares show $\Gamma_L/\Gamma_R=3$.}
\label{fig:s_deep}
\end{figure*}

The dot is a normal region of one site, so Eq.~(\ref{eq:alpha}) applies with $N_N=N_{\rm dot}$. At every point the curvature of $F(\alpha)$ equals $\Var(N_{\rm dot})$ to $6\times10^{-7}$. Interactions suppress the charge fluctuations of the dot. At $\phi=\pi/2$, $\Var(N_{\rm dot})$ falls by a factor of 3.6--7.2 between $U=0$ and $U=10\Gamma$ (Table~\ref{tab:s_dot_var}). The dependence on $\alpha$ nevertheless remains. Deep in the Coulomb-blockade regime it vanishes in absolute terms but not in relative terms (Fig.~\ref{fig:s_deep} and Table~\ref{tab:s_dot_deep}). For $U/\Gamma=10$--80 at $\phi=\pi/2$, $\Var(N_{\rm dot})$ falls roughly as $(\Gamma/U)^{1.2}$, from 0.10--0.14 to 0.011. $F_{\min}$ falls faster, as $(\Gamma/U)^{1.2}$ to $(\Gamma/U)^{1.6}$, with the steeper decay for small $\Delta/\Gamma$. The ratio $F(\alpha)/F_{\min}$ at $\alpha=0$ or 1 therefore grows with $U$ and reaches 1.71--3.61 at $U=80\Gamma$. Its growth slows at large $U$, so the data do not decide whether it saturates. The minimum lies at $\alpha^*=\Gamma_R/\Gamma$ to within $7\times10^{-3}$. Doubling the bond dimension and the chain length changes these quantities by less than $2\times10^{-4}$.

\begin{table}[h]
\caption{\textbf{QFI jumps at the 0--$\pi$ transition of an interacting dot.} Jump of the ground-state QFI at the 0--$\pi$ transition, $F$ after the crossing divided by $F$ before it, at the crossing phase $\phi_c$. At symmetric coupling and $\phi=\pi$ two states of the excited sector are degenerate. That sector is followed by overlap (branch following).}
\label{tab:s_dot_jump}
\begin{ruledtabular}
\begin{tabular}{ccccc}
$U/\Gamma$ & $\Delta/\Gamma$ & $\Gamma_L/\Gamma_R$ & $\phi_c/\pi$ & Jump ratio\\
\hline
5 & 0.5 & 1 & 0.264 & 1.44\\
5 & 0.5 & 3 & 0.311 & 1.08\\
2 & 2.0 & 1 & 0.554 & 1.52\\
2 & 2.0 & 3 & 0.692 & 0.165\\
5 & 0.1 & 1 & 0.775 & 0.88\\
2 & 0.5 & 1 & 0.776 & 0.90\\
2 & 0.1 & 1 & 0.935 & 0.94\\
\end{tabular}
\end{ruledtabular}
\end{table}

\begin{table}[h]
\caption{\textbf{Charge fluctuations of an interacting dot.} Charge variance at $\phi=\pi/2$ for increasing $U/\Gamma$, and $F(\alpha)/F_{\min}$ at the extreme splits $\alpha=0$ and 1 for $U=10\Gamma$.}
\label{tab:s_dot_var}
\begin{ruledtabular}
\begin{tabular}{cccccccc}
$\Delta/\Gamma$ & $\Gamma_L/\Gamma_R$ & 0 & 2 & 5 & 10 & $\alpha=0$ & $\alpha=1$\\
\hline
0.1 & 1 & 0.508 & 0.413 & 0.289 & 0.140 & 1.29 & 1.29\\
0.1 & 3 & 0.509 & 0.413 & 0.289 & 0.140 & 1.10 & 1.83\\
0.5 & 1 & 0.560 & 0.461 & 0.218 & 0.123 & 1.54 & 1.54\\
0.5 & 3 & 0.560 & 0.463 & 0.216 & 0.122 & 1.19 & 2.57\\
2.0 & 1 & 0.697 & 0.626 & 0.149 & 0.097 & 1.77 & 1.77\\
2.0 & 3 & 0.694 & 0.624 & 0.147 & 0.096 & 1.27 & 3.23\\
\end{tabular}
\end{ruledtabular}
\end{table}

\begin{table}[h]
\caption{\textbf{Deep Coulomb blockade.} Interacting dot at $\phi=\pi/2$. Charge variance for $U/\Gamma=20$, 40, and 80, and $F_{\min}$ and $F(\alpha)/F_{\min}$ at $\alpha=0$ and 1 for $U=80\Gamma$.}
\label{tab:s_dot_deep}
\begin{ruledtabular}
\begin{tabular}{cccccccc}
$\Delta/\Gamma$ & $\Gamma_L/\Gamma_R$ & 20 & 40 & 80 & $F_{\min}$ & $\alpha=0$ & $\alpha=1$\\
\hline
0.1 & 1 & 0.0619 & 0.0265 & 0.0107 & 0.00378 & 1.71 & 1.71\\
0.1 & 3 & 0.0618 & 0.0265 & 0.0107 & 0.00283 & 1.24 & 3.13\\
0.5 & 1 & 0.0592 & 0.0261 & 0.0107 & 0.00336 & 1.80 & 1.80\\
0.5 & 3 & 0.0590 & 0.0261 & 0.0107 & 0.00252 & 1.27 & 3.38\\
2.0 & 1 & 0.0528 & 0.0250 & 0.0105 & 0.00301 & 1.87 & 1.87\\
2.0 & 3 & 0.0526 & 0.0249 & 0.0105 & 0.00226 & 1.29 & 3.61\\
\end{tabular}
\end{ruledtabular}
\end{table}

\section{Numerical methods}\label{sec:s_numerics}
The results for semi-infinite leads were obtained from the Green's functions of Sec.~S5, evaluated as described in Sec.~\ref{sec:s_quad}. Finite chains were treated by exact diagonalization of the BdG Hamiltonian in both gauges. We used full diagonalization for $N_L\leq320$. For chains of up to $4000$ sites we used shift-invert Lanczos diagonalization near zero energy, where the Andreev states and their matrix elements are needed. Finite-length, magnetic-impurity, and multichannel junctions were computed with a general solver. An arbitrary device region (on-site potential, pairing, collinear exchange, and bonds with phase weights) is coupled to identical semi-infinite BCS chains. Bound states in the gap and outside the band are located by counting the negative eigenvalues of the Hermitian matrix $M(E)=E-h-\Sigma(E)$, whose eigenvalues increase monotonically with $E$. Residues follow from the null space of $M$, and the continuum uses the quadrature of Sec.~\ref{sec:s_quad}. The solver reproduces the exact chain-model solution to $6.8\times10^{-14}$. For long junctions with opaque barriers, an adaptive quadrature adds breakpoints at the complex poles of the device Green's function and bisects each panel until its spectral weight converges. Leads with different gaps use panels split at every gap and band edge, and the finite-temperature QFI uses the spectral form of Sec.~\ref{sec:s_finite}. The capacitances of Sec.~\ref{sec:s_finite} are computed with axisymmetric quadratic finite elements, and with tetrahedral quadratic elements for the three-dimensional chains. The fixed-parity states enumerate the subgap Fock space exactly (Sec.~\ref{sec:s_parity}). The three-dimensional contacts use Sancho--Rubio surface Green's functions with Brillouin-zone sums, and $F$ is evaluated on the imaginary axis (Sec.~\ref{sec:s_3d}). The interacting dot uses DMRG on Wilson chains (Sec.~\ref{sec:s_dot}). Near degeneracies the excited sector of the dot is followed by an optimal assignment of overlaps between neighboring phases. Degenerate subgap levels of the three-dimensional contacts are merged before their residues are computed.

The sum-rule bounds of Eq.~(\ref{eq:bounds}) hold at every parameter point. For each class of junction, about one percent of the parameter points were also computed by exact diagonalization of finite systems with leads longer than $10\xi$. All agree with the semi-infinite results to better than $10^{-6}$. For long junctions with opaque barriers the adaptive quadrature agrees to $10^{-13}$. The four-site junction was solved by exact diagonalization in the full many-body Fock space (dimension $256$) after a Jordan--Wigner transformation. Derivatives with respect to $\phi$ were computed analytically where possible and otherwise by central finite differences, with step sizes chosen to balance truncation and round-off errors. The analytical results of the main text and of this Supplement agree with these numerical solutions to the accuracies quoted where they appear. In the chain model the bond is fixed by the band-center transmission,
\begin{equation}
t_J=t\,\frac{1-\sqrt{1-\tau}}{\sqrt\tau},
\label{eq:s_tJ}
\end{equation}
which inverts Eq.~(\ref{eq:tau}). The transmission at the Andreev energy, $1-\rho(\kappa_A)^2$, differs from $\tau$ at order $\Delta/t$.

\end{document}